\documentclass[12pt]{article}
\usepackage{amsfonts,amsthm,amsmath,amssymb,upgreek}
\numberwithin{equation}{section}
\usepackage[paper=letterpaper,margin=1in]{geometry}
\usepackage[export]{adjustbox}
\usepackage[numbers,sort&compress]{natbib}
\usepackage{color}
\usepackage[normalem]{ulem}
\usepackage{graphicx}
\usepackage{dcolumn}
\usepackage{bm}
\usepackage{float}
\usepackage{makecell}
\usepackage[caption=false]{subfig}
\usepackage{tikz,mathrsfs}
\usetikzlibrary{decorations.pathmorphing, decorations.markings, arrows.meta}
\usetikzlibrary{shadings}
\usepackage{hyperref}
\hypersetup{
    colorlinks=true,
    linktoc=page,
    linkcolor=blue,
    urlcolor=magenta,
    citecolor=blue
}
\newcommand{\be}{\begin{equation}}
\newcommand{\ee}{\end{equation}}
\newcommand{\bea}{\begin{eqnarray}}
\newcommand{\eea}{\end{eqnarray}}
\newcommand{\dd}{\text{d}}

\newcommand{\daggerfootnote}[1]{%
    \renewcommand{\thefootnote}{\fnsymbol{footnote}}%
    \footnote[2]{#1}
    \renewcommand{\thefootnote}{\arabic{footnote}}%
}

\begin{document}

\thispagestyle{empty}

\vspace*{.5cm}
\begin{center}

{\bf {\Large Topological Diagnostic for Near-Horizon Lichnerowicz Lifting}\\
\vspace{1cm}}

 {\bf Yu-Qi Liu and Peng Cheng\daggerfootnote{p.cheng.nl@outlook.com}}\\
  \bigskip \rm

\bigskip

Center for Joint Quantum Studies and Department of Physics,\\
School of Science, Tianjin University, Tianjin 300350, China\\

\rm

\vspace{2.5cm}
{\bf Abstract}
\end{center}
\begin{quotation}

Near-extremal black holes support soft tensor modes whose finite-temperature lifting is characterized by a discrete sign. Previous analyses of the Lichnerowicz spectrum have shown that this sign is determined by the geometry of the two-dimensional near-horizon throat. How this sign is encoded in the parent black hole geometry, however, remains less clear. In this work, we combine the analysis of soft-mode lifting with the topological charge method developed in black hole thermodynamics. We show that, for a fixed choice of orientation, the local topological charge of an extremal branch coincides with the spectral sign governing the lifting of near-horizon tensor zero modes. We examine this correspondence across several families of black holes, including a nontrivial example with multiple horizons in a theory of gravity coupled to nonlinear electrodynamics. Our results establish a direct correspondence between the local topological properties of the parent black hole geometry and the spectral behavior of near-horizon quantum fluctuations.

\end{quotation}

\vspace{1cm}

\setcounter{page}{0}
\setcounter{tocdepth}{2}
\setcounter{footnote}{0}


\newpage
\noindent\rule[-10pt]{\linewidth}{0.05em}\par
\tableofcontents
\noindent\rule[-10pt]{\linewidth}{0.05em}\par


\section{Introduction}
\label{intro}

Black hole thermodynamics ties together classical geometry, quantum field theory, and the gravitational path integral. The Bekenstein-Hawking entropy, Hawking radiation, and Euclidean partition function approach suggest that a black hole should be treated as a quantum statistical system rather than as a purely classical solution \cite{Bekenstein:1973ur,Hawking:1975vcx,Gibbons:1976ue}.
Near-extremal black holes have attracted considerable interest because their long near-horizon throats support gravitational modes that become soft as the temperature approaches zero. Quantum fluctuations of these modes can substantially modify the temperature dependence of black hole energy and entropy~\cite{Iliesiu:2020nearExtremal,Rakic:2023nearKerr}. Recent studies of logarithmic corrections, near-horizon zero modes, and nearly two-dimensional gravity have sharpened this picture in charged, rotating, and de Sitter examples \cite{Banerjee:2023RN,Banerjee:2024logs,Iliesiu:2022onk,Kapec:2023ruw,Maulik:2024dwq,Maulik:2025phe,Blacker:2025zca,PandoZayas:2026vbg,Kolanowski:2024zrq,Kapec:2024zdj,Xu:2025dku}.

To understand this infrared behavior, we focus on metric perturbations whose Lichnerowicz eigenvalues vanish in the extremal limit. At extremality, large diffeomorphisms that reparametrize the boundary time of the near-horizon geometry generate a family of normalizable transverse-traceless tensor zero modes. The quadratic Euclidean action vanishes along these directions, leading to an infrared divergence in the Gaussian approximation to the gravitational path integral. When a small nonzero Hawking temperature $T$ is introduced, the leading deformation of the near-horizon geometry lifts these zero modes, giving rise to eigenvalues linear in $T$.
Recent studies have shown that the leading eigenvalue shift takes a universal form for a broad class of four-dimensional near-extremal black holes \cite{Cheng:2026urz}. With the proper normalization, the first-order eigenvalue shift is given by
\begin{equation}
    \delta\lambda_n
    =\frac{1}{\langle\sigma\rangle}\,
     \frac{\varepsilon_i}{16G}\,
     \frac{|n|T}{r_i},
    \qquad |n|\geq 2,
    \label{eq:intro-static-lift}
\end{equation}
where $r_i$ denotes the degenerate horizon radius, $n$ is the Fourier mode number, and $\langle\sigma\rangle$ is a positive angular average that reduces to unity for static spherically symmetric black holes. The parameter $\varepsilon_i$ encodes the dependence of the spectral sign on the extremal branch under consideration.
An important feature of Eq.~\eqref{eq:intro-static-lift} is that all factors multiplying $\varepsilon_i$ are positive for $T>0$. Consequently, $\varepsilon_i$ alone determines whether the tensor eigenvalues move above or below zero as the temperature is raised. Although the cold and Nariai branches exhibit the same linear dependence on $|n|T$, their eigenvalue shifts have opposite signs. On the cold branch, $\varepsilon_i=+1$, and the Gaussian integral over each real soft-mode amplitude converges. On the Nariai branch, $\varepsilon_i=-1$, and the corresponding Gaussian integral diverges along the real axis, requiring an appropriate prescription for the integration contour.
In the ultracold limit, no normalizable tensor modes of this family survive under the assumed boundary conditions, and we therefore set $\varepsilon_i=0$.
The spectral sign plays a crucial role in determining the behavior of quantum fluctuations in the near-horizon tensor sector.

Despite the simplicity of Eq.~\eqref{eq:intro-static-lift}, extracting $\varepsilon_i$ directly from the spectrum is a nontrivial task. The large diffeomorphisms identify the zero modes at extremality, but the direction in which their eigenvalues depart from zero depends on the first-order deformation of the Lichnerowicz operator. A direct calculation requires constructing the relevant large diffeomorphisms, identifying the induced tensor perturbations that satisfy the transverse-traceless conditions, and establishing their normalizability under the prescribed boundary conditions. One must then evaluate the matrix elements of the perturbed Lichnerowicz operator between these modes. The calculation becomes particularly involved for rotating black holes, where the angular dependence of the near-horizon geometry introduces additional contributions to the projection. Nevertheless, the detailed radial Taylor coefficients of the parent metric cancel in the normalized matrix element, leaving the simple expression in Eq.~\eqref{eq:intro-static-lift}.
The discrete nature of $\varepsilon_i$ and its dependence on the extremal branch suggest that the spectral sign may admit a more direct geometric characterization. In particular, different pairs of horizons can coalesce within the same family of black hole solutions, giving rise to opposite spectral signs. This observation raises a natural question. Can a topological quantity constructed directly from the parent black hole geometry distinguish these extremal branches and predict the sign of the eigenvalue shift without explicitly solving for the near-horizon tensor modes?

To address this question, we adopt the topological charge method developed within the framework of topological current theory~\cite{Duan:1979ucg,Duan:1984ws} and subsequently applied to black hole thermodynamics \cite{Wei:2021vdx,Wei:2022dzw,Fan:2022bsq,Fang:2022rsb, Wei:2024gfz,Wu:2024asq}. In previous studies, this method has provided a useful tool for classifying thermodynamic critical points and distinguishing different equilibrium branches of black holes ~\cite{Du:2023dStopology,Zhu:2025rotating}.
Moreover, Ref. \cite{Bhattacharya:2024extremal} assigned a topological charge to an extremal point using the black hole mass as a thermodynamic potential.
These applications motivate us to investigate whether a similar topological approach can be used to determine the spectral sign of near-horizon tensor soft modes.
In this work, we construct a two-component vector field directly from the radial metric function of the parent black hole and an auxiliary angular function. Each degenerate horizon corresponds to an isolated zero of the vector field, around which a local topological charge $Q_i$ can be defined through the winding number of the normalized vector field. This construction requires only the local geometric information contained in the parent metric and can be carried out before taking the near-horizon limit.

By comparing the independently calculated topological charges with the spectral signs in Eq.~\eqref{eq:intro-static-lift}, we establish the correspondence $Q_i=\varepsilon_i$ for the regular double horizons considered here. With our orientation convention, the cold branches carry a topological charge of $+1$, while the Nariai and Nariai-like branches carry a charge of $-1$. Consequently, determining whether the tensor eigenvalues acquire positive or negative corrections at small temperatures reduces to evaluating the local winding number of the auxiliary vector field. This provides a simple geometric criterion for determining the spectral sign without explicitly constructing the large diffeomorphisms, normalizing the induced tensor modes, or evaluating the perturbed Lichnerowicz operator. The correspondence applies to the tensor soft modes satisfying the relevant normalizability and boundary conditions. 

In this paper, we show that the local topological charge corresponds to  the sign $\varepsilon$ of the leading tensor eigenvalue shift on each extremal branch. 
The paper is organized as follows.
Sec.~\ref{sec2} reviews the lifting of near-horizon tensor soft modes and introduces the sign parameter, starting from a stationary rotating parent geometry.
Sec.~\ref{top} reviews the topological current construction and applies it to the Kerr-dS black hole.
Sec.~\ref{example} examines the correspondence across a variety of black hole geometries, with particular emphasis on a nontrivial example with four horizons, and explores its geometric origin.
Sec.~\ref{con} summarizes our main results and provides an outlook on future work.
In App.~\ref{AppA}, we calculate the corresponding eigenvalue correction in different near extremal limits for the multihorizon black holes.

\section{Near-horizon soft modes and the sign parameter}
\label{sec2}

Gravitational fluctuations near the horizon play a central role in the low-temperature behavior of near-extremal black holes.
In particular, tensor perturbations for which the quadratic action vanishes at extremality can acquire a discrete set of eigenvalues proportional to the temperature $T$.
As the black hole approaches extremality, these eigenvalues tend to zero, giving rise to a distinctive contribution to the one-loop partition function.
We revisit the Lichnerowicz analysis to explain how the eigenvalue shifts are calculated and to examine the positivity of the discrete spectrum in different near-horizon geometries.
We use a discrete parameter $\varepsilon$ to distinguish a positive shift ($\varepsilon=+1$), a negative shift ($\varepsilon=-1$), and the absence of normalizable modes in this sector ($\varepsilon=0$).
We illustrate the analysis with Kerr black holes in asymptotically de Sitter spacetime (Kerr-dS), for which several extremal limits arise within the same family of solutions.

\subsection{Near-horizon geometry and tensor zero modes}
\label{sec:tensor-zero-modes}

\begin{figure}[htbp]
\centering
%
%
\includegraphics[width=0.5\linewidth]{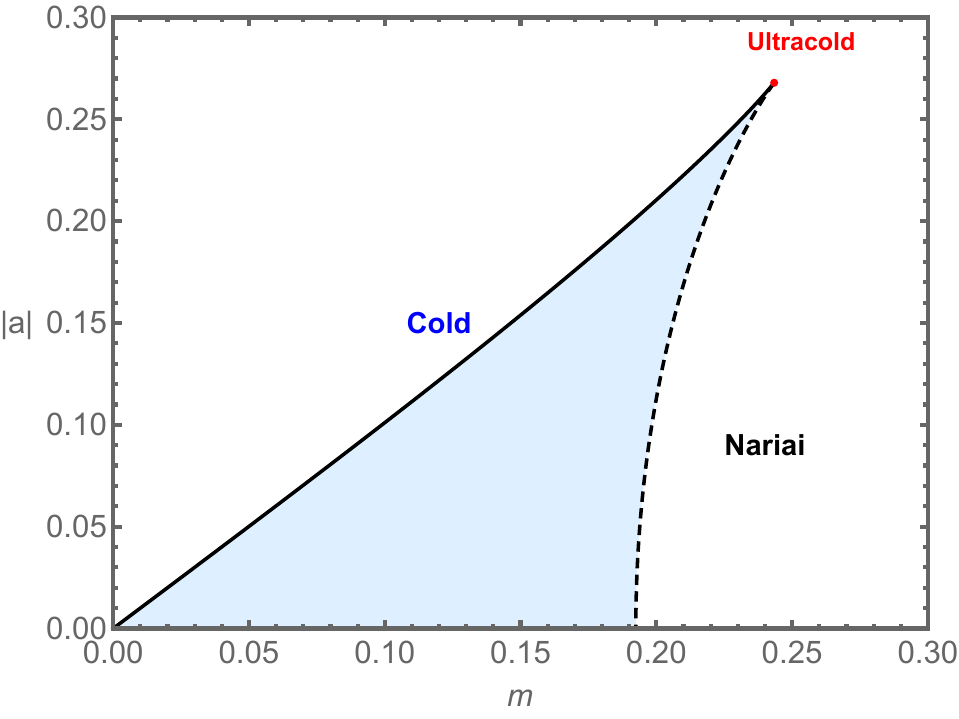}
\caption{Kerr-dS$_4$ branch structure for $L=1$. The shaded region denotes the black hole domain. The solid curve marks the cold branch, while the Nariai boundary is indicated by the dashed black line. The red point represents the ultracold endpoint where the cold and Nariai branches meet.}
\label{fig:shark-fin}
\end{figure}

The four-dimensional Kerr-dS family is particularly well suited to this analysis because it admits cold, Nariai, and ultracold limits.
The Kerr-dS line element in Boyer-Lindquist coordinates is
\begin{equation}
\begin{aligned}
\dd s^2={}&-\frac{\Delta_r}{\Sigma}
 \left(\dd t-\frac{a\sin^2\theta}{\Xi}\dd\phi\right)^2
 +\frac{\Sigma}{\Delta_r}\dd r^2
 +\frac{\Sigma}{\Delta_\theta}\dd\theta^2\\
&+\frac{\Delta_\theta\sin^2\theta}{\Sigma}
 \left(a\,\dd t-\frac{r^2+a^2}{\Xi}\dd\phi\right)^2,
\end{aligned}
\label{eq:kds-parent}
\end{equation}
where
\begin{equation}
\begin{aligned}
 \Delta_r&=(r^2+a^2)\left(1-\frac{r^2}{L^2}\right)-2mr,
 & \Sigma&=r^2+a^2\cos^2\theta,\\
 \Delta_\theta&=1+\frac{a^2}{L^2}\cos^2\theta,
 & \Xi&=1+\frac{a^2}{L^2}.
\end{aligned}
\label{eq:kds-functions}
\end{equation}
Here $m$ denotes the mass parameter, $a$ the rotation parameter, and $L$ the de Sitter radius, related to the cosmological constant by $\Lambda=3/L^2$.
The positive roots of $\Delta_r$ locate the horizons.
The cold limit occurs when the inner and outer black hole horizons merge, $r_-=r_+$.
In the Nariai limit, the outer black hole horizon coincides with the cosmological horizon, $r_+=r_c$.
The ultracold limit is reached when all three horizons coincide.
Figure~\ref{fig:shark-fin} shows where these three limits occur in the Kerr-dS parameter space.
We denote the common radius of the merging horizons by $r_i$, which satisfies
\begin{equation}
 \Delta_r(r_i)=0,\qquad \Delta_r'(r_i)=0.
 \label{eq:top-extremal-static}
\end{equation}
Although the three limits yield different near-horizon geometries, we denote their two-dimensional bases by the same symbol $\mathcal M_2$.
At the ultracold endpoint one generally needs a separate near-horizon scaling, and we retain this notation for the resulting base.
With this notation we can discuss the construction of tensor perturbations without specifying the geometry of the base in advance.

To isolate the near-horizon region that supports the soft modes, we first introduce an azimuthal coordinate $\hat\phi$ that corotates with the degenerate horizon.
We then zoom in on the radial interval around $r_i$ and rescale time so that both the temporal and radial terms in the metric remain finite in the limit~\cite{Kunduri:2013review}.
These two coordinates span the base $\mathcal M_2$.
Restoring the angular directions gives the four-dimensional near-horizon metric
\begin{equation}
\begin{aligned}
\mathrm{d} s^2_{\mathrm{NH}}&=\sigma(\theta)\,\mathrm{d} s^2_{\mathcal M_2}+\mathrm{d}s_{\mathrm{ang}}^2\\
&=\sigma(\theta)\,\mathrm{d} s^2_{\mathcal M_2}
 +\left[g_{\theta\theta}(r_i,\theta)\,\mathrm{d}\theta^2
 +g_{\phi\phi}(r_i,\theta)\big(\mathrm{d}\hat\phi+\mathcal A\big)^2 \right].
\end{aligned}
\label{eq:KerrNH}
\end{equation}
The one-form $\mathcal A$ on the base encodes the coupling between the azimuthal direction and time.
The corotating frame and the near-horizon limit thus reveal a warped geometry with a circle fiber over $\mathcal M_2$.
The warp factor $\sigma(\theta)$ sets the overall scale of the two-dimensional metric at each latitude, while the azimuthal coordinate parametrizes the fiber.
To see where $\sigma(\theta)$ comes from, we factor the radial component of the inverse metric before taking the near-horizon limit,
\begin{equation}
 g^{rr}=\frac{\Delta_r}{r^2}\,\frac{r^2}{\Sigma},
 \qquad
 \sigma(\theta)=\frac{\Sigma(r_i,\theta)}{r_i^2}
               =1+\frac{a^2}{r_i^2}\cos^2\theta .
 \label{eq:kds-warp}
\end{equation}
Denoting the radial factor at the degenerate horizon by $f(r_i)$, we obtain
\begin{equation}
 \left.\frac{\Delta_r}{\Sigma}\right|_{r=r_i}
 =\frac{\Delta_r(r_i)}{r_i^2}\,\frac{1}{\sigma(\theta)}
 \equiv f(r_i)\,\frac{1}{\sigma(\theta)} .
 \label{eq:kds-separation}
\end{equation}
The radial function determines how the geometry varies along the near-horizon radial coordinate, while $\sigma(\theta)$ describes how the two-dimensional base is embedded in the rotating spacetime.
The reparametrization modes thus satisfy a differential equation on $\mathcal M_2$. The angular dependence enters when we project the four-dimensional fluctuation operator onto these modes with their bulk normalization.

To see how the near-horizon geometry enters the quantum calculation, consider a small fluctuation $h_{\mu\nu}$ about the extremal background $\bar g_{\mu\nu}$.
Since $\bar g_{\mu\nu}$ satisfies the Einstein equations, the first variation of the action vanishes.
The leading contribution is therefore quadratic in $h_{\mu\nu}$, with a kernel determined by the Lichnerowicz operator $\Delta_L$.
We restrict attention to transverse and traceless (TT) tensor perturbations, which satisfy
\begin{equation}
 \bar\nabla^\mu h_{\mu\nu}=0,
 \qquad
 \bar g^{\mu\nu}h_{\mu\nu}=0.
 \label{eq:kds-tt}
\end{equation}
Using the background Einstein equations, we can write the quadratic form in this sector as
\begin{equation}
\begin{aligned}
 h^*_{\alpha\beta}\Delta_L^{\alpha\beta\mu\nu}h_{\mu\nu}
 &=h^*_{\alpha\beta}
 \left(\frac12\bar g^{\alpha\mu}\bar g^{\beta\nu}\bar\square
       +\bar R^{\alpha\mu\beta\nu}\right)h_{\mu\nu}\\
 &\quad+8\pi G\left(
 \delta T^{\mu\nu}h_{\mu\nu}
 +h^*_{\alpha\beta}\bar g^{\beta\nu}\bar T^{\alpha\mu}h_{\mu\nu}
 \right),
\end{aligned}
\label{Loperator}
\end{equation}
where $\bar\square=\bar\nabla_\rho\bar\nabla^\rho$, and $\bar T^{\mu\nu}$ and $\delta T^{\mu\nu}$ denote the background stress tensor and its linear response, respectively.
For complex modes, the response in the first matter term is evaluated on the conjugate perturbation $h^*_{\mu\nu}$.
The background Einstein equations have eliminated the explicit cosmological constant term.
The vacuum Kerr-dS solution has no additional matter stress tensor, so both matter terms vanish.
Only the geometric part of the operator enters the tensor fluctuation problem considered here.

The role of this operator becomes clear in the Euclidean gravitational path integral.
If $I[g]$ denotes the Euclidean action, the leading term in the saddle-point approximation is the classical contribution $Z_{\mathrm{cl}}=e^{-I[\bar g]}$.
Keeping the tensor fluctuations to quadratic order gives
\begin{equation}
 Z\simeq Z_{\mathrm{cl}}\int\mathcal D h\,\exp\big[-I^{(2)}[h]\big],
 \label{eq:kds-partition}
\end{equation}
where
\begin{equation}
 I^{(2)}[h]=\frac{1}{32\pi G}
 \int \dd^4x\sqrt{\bar g}\,
 h^*_{\alpha\beta}\Delta_L^{\alpha\beta\mu\nu}h_{\mu\nu}.
 \label{eq:kds-action}
\end{equation}
The coefficient $1/(32\pi G)$ includes the usual factor of $1/2$ from the second-order expansion of the Einstein-Hilbert action.
We define the kernel of the quadratic action by
\begin{equation}
 D_L=\frac{\Delta_L}{32\pi G}.
 \label{eq:kds-kernel}
\end{equation}
All eigenvalues discussed below refer to $D_L$.
For the nonzero tensor modes, Gaussian integration gives the determinant factor
\begin{equation}
 Z_{\mathrm{n.z.}}\propto\big(\det{}'D_L\big)^{-1/2},
 \label{eq:nonzero-determinant}
\end{equation}
where the prime excludes the zero modes.
At extremality the quadratic action vanishes along the zero-mode directions, so these modes cannot be included in the same Gaussian determinant.
We must treat them separately and retain the small action they acquire away from extremality.

We now turn to the origin of these zero modes.
The tensor perturbations of interest have support on $\mathcal M_2$ and arise from diffeomorphisms of this base.
Let $x^a$ be coordinates on $\mathcal M_2$ and $\bar g_{ab}$ its background metric.
An infinitesimal diffeomorphism generated by a vector field $\zeta^a$ induces the two-dimensional perturbation
\begin{equation}
 h_{ab}=\mathcal L_\zeta\bar g_{ab}
       =\bar\nabla_a\zeta_b+\bar\nabla_b\zeta_a.
 \label{eq:kds-lie}
\end{equation}
We obtain the four-dimensional perturbation by embedding this tensor in the near-horizon metric with the appropriate warp factor.
Tracelessness requires $\bar\nabla_a\zeta^a=0$, which we can solve locally in terms of a scalar potential $\Phi$ by writing
\begin{equation}
 \zeta^a=\epsilon^{ab}\bar\nabla_b\Phi,
 \label{eq:kds-vector}
\end{equation}
where $\epsilon^{ab}$ is the Levi-Civita tensor on $\mathcal M_2$.
Transversality then imposes a differential equation on $\Phi$.
For the near-horizon reparametrizations, we can remove an irrelevant additive constant from $\Phi$ and write this equation as
\begin{equation}
 \left(\bar\nabla_a\bar\nabla^a+R_2\right)\Phi=0,
 \label{2d-eom}
\end{equation}
where $R_2$ is the Ricci scalar of $\mathcal M_2$.
Constructing the tensor perturbations thus reduces to finding suitable solutions of a scalar equation on the base.
To decide whether a given diffeomorphism generates an admissible fluctuation in the path integral, we must also examine the norm of the induced perturbation $h_{ab}$.

With a dimensionless Euclidean time coordinate $\tau$ of period $2\pi$, we decompose the solutions into Fourier modes,
\begin{equation}
 \Phi^{(n)}=\mathcal N_n e^{in\tau}\phi_n,
 \qquad n\in\mathbb Z,
 \label{eq:kds-fourier}
\end{equation}
where $\phi_n$ is a function of the remaining coordinate on $\mathcal M_2$ and $\mathcal N_n$ is a normalization constant.
In terms of a dimensionless radial coordinate $y$, Eq.~\eqref{2d-eom} takes the form
\begin{equation}
 \frac{\dd}{\dd y}\left[(y^2-1)\frac{\dd\phi_n}{\dd y}\right]
 -\left(\frac{n^2}{y^2-1}+2\right)\phi_n=0 .
 \label{eq:kds-radial}
\end{equation}
The cold and Nariai limits both yield the local equation~\eqref{eq:kds-radial}, although the coordinate ranges and regularity conditions differ.
The candidate tensor zero modes are generated by the solution
\begin{equation}
 \Phi_n=\mathcal N_n e^{in\tau}
 \left(\frac{y-1}{y+1}\right)^{|n|/2}(y+|n|).
 \label{eq:kds-potential}
\end{equation}
The relevant diffeomorphisms act nontrivially on the near-horizon boundary data and hence cannot be removed as ordinary gauge transformations.
In the nondegenerate reparametrization sector, the modes with $n=0,\pm1$ generate exact isometries and yield no independent tensor perturbations.
The nontrivial modes therefore have $|n|\geq2$.

We must still check that the tensor perturbations are regular and normalizable.
We determine $\mathcal N_n$ from the bulk orthonormality condition $\left\langle h^{(n)}\middle|h^{(m)}\right\rangle=\delta_{nm}$.
Normalization is essential because the same boundary reparametrization amplitude can induce tensor perturbations with different bulk norms on different backgrounds.
Up to geometric factors independent of $n$, the radial mode construction gives
\begin{equation}
 \mathcal N_n^2\propto
 \frac{\varepsilon}{|n|(n^2-1)},
 \qquad |n|\geq2.
 \label{eq:kds-normalization}
\end{equation}
The discrete parameter $\varepsilon$ enters through this construction.
On the cold branch $\varepsilon=+1$, while $\varepsilon=-1$ records the sign of the analytically continued matrix element on the Nariai branch.
This sign is a property of the quadratic form itself.
Multiplying a cold-branch tensor mode by an arbitrary phase leaves both its Hermitian norm and the corresponding matrix element unchanged.
At the ultracold endpoint the radial equation changes, so normalizability must be checked anew.
The norm of every mode with $|n|\geq2$ diverges in this limit.
We therefore use $\varepsilon=0$ at the ultracold endpoint to indicate that no normalizable tensor mode survives in this family.

\subsection{Eigenvalue lifting}
\label{sec:eigenvalue-lifting}

At extremality, the tensor modes that satisfy the above conditions obey
\begin{equation}
 \bar\Delta_L h^{(n)}=0.
 \label{eq:kds-zero}
\end{equation}
Moving slightly away from extremality introduces a small positive horizon temperature $T$ and deforms the near-horizon metric.
For a smooth deformation about extremality, we can expand the metric as
\begin{equation}
 g_{\mu\nu}(T)=\bar g_{\mu\nu}+T\,\delta g_{\mu\nu}+\mathcal \mathcal{O}(T^2)
 \label{eq:thermal-metric}
\end{equation}
and the Lichnerowicz operator as
\begin{equation}
 \Delta_L(T)=\bar\Delta_L+\delta\Delta_L+\mathcal \mathcal{O}(T^2),
 \label{eq:kds-deformation}
\end{equation}
where $\delta\Delta_L$ denotes the full term linear in $T$.
Here $T$ is the temperature of the horizon on the chosen near-extremal branch.
The other horizons of the parent spacetime need not share this temperature.
Under this deformation, the zero modes of the extremal geometry acquire a nonzero quadratic action.
Since the deformation preserves Euclidean time translations, we can treat each Fourier sector of the soft modes independently at first order.

The unperturbed eigenvalues vanish, so we obtain the first-order shifts by projecting
\begin{equation}
 \delta D_L=\frac{\delta\Delta_L}{32\pi G}
 \label{eq:kernel-variation}
\end{equation}
onto the orthonormal basis of zero modes.
For a mode normalized according to the bulk orthonormality condition, the shift is
\begin{equation}
 \delta\lambda_n=\frac{1}{32\pi G}
 \int \dd^4x\sqrt{\bar g}\,
 h_{\alpha\beta}^{(n)*}\,\delta\Delta_L^{\alpha\beta\mu\nu}\,
 h_{\mu\nu}^{(n)}.
 \label{eq:matrix-element}
\end{equation}
The extremal near-horizon metric fixes the zero modes, but the operator deformation also probes the parent spacetime.
In particular, it depends on higher-order terms in the Taylor expansion of the radial metric function about the degenerate horizon.
The integrand in Eq.~\eqref{eq:matrix-element} thus gives little indication that the eigenvalue shift should take a simple form. For the relation between near-horizon and full spacetime perturbations in asymptotically flat Kerr, see Ref.~\cite{Castro:2021NHEK}.

Evaluating this matrix element requires both the radial integral and the bulk normalization of the tensor modes.
As shown in Ref.~\cite{Cheng:2026urz}, the terms proportional to the cubic Taylor coefficient integrate to zero, and the remaining dependence on the quadratic coefficient cancels against the bulk normalization factor.
The radial contribution then depends on the horizon scale and the discrete parameter $\varepsilon$, with no separate dependence on either Taylor coefficient.
Thus the details of the radial profile needed to compute the operator locally drop out of the normalized eigenvalue shift.

For the tensor modes generated by near-horizon reparametrizations of Kerr-dS, rotation enters through the angular projection of the radial result.
The volume element contributes a factor of $\sigma(\theta)$ to the bulk norm, while the deformation of the two-dimensional operator supplies a factor of $1/\sigma(\theta)$.
The numerator of the normalized matrix element consequently carries the weight $\sin\theta$, whereas the norm carries the weight $\sigma(\theta)\sin\theta$.
The ratio of the two angular integrals gives the projection factor $1/\langle\sigma\rangle$, where
\begin{equation}
 \langle\sigma\rangle
 =\frac{\displaystyle\int_0^\pi\sigma(\theta)\sin\theta\,\dd\theta}
       {\displaystyle\int_0^\pi\sin\theta\,\dd\theta}
 =1+\frac{a^2}{3r_i^2}.
 \label{sigma-define}
\end{equation}
Combining the radial contribution with this angular projection gives the leading eigenvalue shift
\begin{equation}
 \delta\lambda_n=
 \frac{1}{\langle\sigma\rangle}\,
 \frac{\varepsilon}{16G}\,
 \frac{|n|T}{r_i},
 \qquad |n|\geq2.
 \label{eq:universal-epsilon}
\end{equation}
Equation~\eqref{eq:universal-epsilon} applies whenever the corresponding sector of tensor soft modes exists.
The angular factor is strictly positive and reduces to unity in the static limit, so it can change only the magnitude of the shift.
The shift is linear in both $|n|$ and $T$, and its sign is fixed entirely by $\varepsilon$.
When the lifted eigenvalues are positive, the Gaussian integrals over the real mode amplitudes converge.
A negative quadratic form requires a separate choice of integration contour.
For positive shifts, the soft modes contribute
\begin{equation}
 \delta\log Z_{\mathrm{soft}}
 =-\frac12\sum_{|n|\geq2}\log\delta\lambda_n .
 \label{eq:kds-logZ}
\end{equation}
The sign of the shift characterizes the chosen tensor sector and by itself cannot establish the stability of the full gravitational saddle.

The relation between bulk tensor modes and boundary reparametrizations helps explain the simple $|n|T$ dependence. For rotating black holes with an $\mathrm{AdS}_2$ throat, the low-temperature dynamics can be described by Jackiw-Teitelboim gravity~\cite{Moitra:2019rotating,Maldacena:2016upp,Stanford:2017thb}.
When a Schwarzian description applies, the quadratic action for boundary reparametrizations has a Fourier kernel proportional to $Tn^2(n^2-1)$.
For fixed boundary amplitude, the squared norm of the induced bulk tensor mode scales as $|n|(n^2-1)$.
In a normalized tensor basis, the extra dependence on the Fourier index cancels, leaving a kernel proportional to $|n|T$.
One can also recover the Fourier dependence of the quadratic Schwarzian kernel directly from the projected bulk action before normalizing the modes~\cite{Cheng:2026urz}.
The radial integral can be expressed in terms of data at the boundary of the scaled near-horizon region, which explains the infrared origin of this spectral agreement.
This matching does not require the full one-loop determinant to coincide with the Schwarzian path integral.

Equation~\eqref{eq:universal-epsilon} separates the universal dependence on mode number and temperature from the geometric data that set the magnitude and sign of the shift.
As the derivation illustrates, finding the extremal near-horizon metric is only the first step.
One must then solve the mode equation, construct the tensor perturbations, check their boundary conditions and normalizability, and evaluate the operator deformation in the normalized basis.
Yet once these steps are complete, a single discrete parameter $\varepsilon$ contains all the information needed to determine the sign of the leading shift.
This discrete information survives even though much of the continuous geometric information about the parent spacetime cancels out.

Extracting $\varepsilon$ from the spectrum is laborious, as it requires taking the near-horizon limit, constructing the diffeomorphisms of the throat, normalizing the induced tensor modes and, when necessary, analytically continuing the local quadratic form.
This suggests looking for a more direct way to determine the sign.
Can we read off $\varepsilon$ from a geometric quantity in the parent spacetime without explicitly solving for and normalizing the tensor modes?
In Section~\ref{top} we answer this question by studying the topology of the parent spacetime.

\section{Topological charge as a  diagnostic of the spectral sign}
\label{top}

The distinction between the cold and Nariai limits is already encoded in the horizon structure of the parent spacetime. In both limits, two adjacent horizons coalesce to form a degenerate horizon. However, the radial metric function has a local minimum at the degenerate horizon in the cold limit and a local maximum in the Nariai limit. Consequently, its first derivative changes sign in opposite directions across the corresponding double roots. This observation suggests that the geometric distinction between the two extremal branches can be captured by a local topological invariant.

Within the framework of the $\phi$-mapping topological current theory~\cite{Duan:1979ucg,Duan:1984ws}, each isolated zero of a two-component vector field is assigned a local topological charge, defined by the winding number of the normalized vector field along a positively oriented closed contour enclosing only that zero. In black hole thermodynamics, this approach has been successfully applied to the classification of thermodynamic critical points~\cite{Wei:2021vdx}. Furthermore, winding numbers constructed from the generalized off-shell free energy have been used to distinguish locally stable and unstable equilibrium branches~\cite{Wei:2022dzw,Fan:2022bsq,Fang:2022rsb, Wei:2024gfz,Wu:2024asq}.
Motivated by these applications, we extend the topological approach to the study of near-horizon tensor soft modes. In the present construction, the auxiliary vector field is defined directly in terms of the radial metric function of the parent spacetime, such that each degenerate horizon corresponds to an isolated zero of the vector field. The associated local winding number $Q_i$ can then be compared with the independently determined spectral sign $\varepsilon_i$. Establishing a correspondence between these two quantities would provide a geometric criterion for determining the sign of the first-order eigenvalue shift without explicitly computing the spectrum of the tensor soft modes.

As a concrete example, we first consider the Kerr-dS$_4$ black hole, which admits cold, Nariai, and ultracold limits~\cite{Mariani:2025hee}. The cold and Nariai branches provide a direct test of whether the local winding number reproduces the opposite spectral signs within a single family of black hole solutions. The ultracold endpoint further allows the correspondence to be examined when three horizons coincide.

\subsection{The topological current theory}

We begin by briefly reviewing Duan's $\phi$-mapping topological current theory. We use the standard local form of the $\phi$-mapping construction. For a two-component vector field, which can be written as follows
\begin{equation}
\phi=\left(\phi^r,\phi^\theta\right).
\end{equation}
One can define the normalized map from the punctured plane to the unit circle
\begin{equation}
n^a=\frac{\phi^a}{|\phi|},\qquad |\phi|=\sqrt{(\phi^r)^2+(\phi^\theta)^2}, \qquad a=1,2.
\end{equation}
The current
\begin{equation}
{j^\mu } = \frac{1}{{2\pi }} {\epsilon ^{\mu \nu \rho }} {\epsilon _{ab}} {\partial _\nu }({n^a}{\partial _\rho }{n^b}), \qquad  \mu ,\nu ,\rho  = 0,1,2, \label{eq:j}
\end{equation}
is identically conserved, $\partial_\mu j^\mu=0$, wherever the map is smooth.
Its support is concentrated at the zeros of $\phi$, because the angular variable of $n^a$ can wind only around points where the normalization becomes singular. 
Equivalently, Eq. (\ref{eq:j}) can be expressed as
\begin{equation}
j^\mu=\delta^2(\phi)J^\mu\left(\frac{\phi}{x}\right), \qquad \text{with}\quad J^\mu\left(\frac{\phi}{x}\right)=\frac12\epsilon^{\mu\nu\rho}\epsilon_{ab}\partial_\nu\phi^a\,\partial_\rho\phi^b .
\end{equation}

Evidently, $j^\mu$ is non-trivial only at the zeros of $\phi^a$, i.e., where $\phi^a (x^i) = 0$. For isolated regular zeros $\vec z_i$ with $J^0\ne 0$, the components of $j^\mu$ can be expressed with the identity of the $\delta$-function as
\bea
{j^i } = {\delta ^2}\left( \phi  \right)J^0\left( {\frac{\phi }{x}} \right) u^i,\\
{j^0} = \sum\limits_{i = 1}^N {{\beta _i}{\eta _i}{\delta ^2}\left( {\vec{x}  - {{\vec{z} }_i}} \right)} ,
\eea
where
\be
u^i=\frac{dx^i}{dt}=\frac{J^i\left( {\frac{\phi }{x}} \right)}{J^0\left( {\frac{\phi }{x}} \right)}.
\ee
Here, the Hopf index $\beta_i$ is a positive integer counting the winding of the field around the zero $\vec{z}_i$, and we assume $N$ such solutions exist. The Brouwer degree is given by $\eta_i = \text{sign} \bigl[ J^0 (\phi/x) |_{\vec{z}_i} \bigr] = \pm 1$. The total topological charge in a given region $\Sigma$ is therefore
\be
Q = \int\limits_\Sigma  {{j^0}{d^2}x}  = \sum\limits_{i = 1}^N {{\beta _i}{\eta _i}}  = \sum\limits_{i = 1}^N {{\omega _i}} ,
\ee
where $\omega_i$ is the winding number associated with the $i$-th zero of $\phi$ inside $\Sigma$. 

The same charge can be evaluated by the angular variation of the normalized vector field along a contour $C$ enclosing one zero and no other zeros.  Writing $\Omega$ for a continuous choice of phase along the traversal of $C$,
\begin{equation}
\Omega=\arctan\left(\frac{n^2}{n^1}\right), \qquad \dd\Omega=\epsilon_{ab}n^a\dd n^b,
\end{equation}
one finds
\begin{equation}
Q_i=\frac{1}{2\pi}\oint_C \epsilon_{ab}n^a\partial_j n^b\dd x^j =\frac{\Delta\Omega}{2\pi} . \label{eq:top-contour-charge}
\end{equation}
This is the formula used in the winding plots below.

For the static black holes considered here, we define a two-component
vector field on the $(r,\theta)$ plane by
\begin{eqnarray}
\phi^r &=& f'(r),\nonumber\\ \phi^\theta &=& -\cot\theta\csc\theta , \label{eq:top-static-vector}
\end{eqnarray}
where $f(r)$ is the radial metric function. We express $r$ and $f$ in fixed positive units before normalizing the field. The auxiliary angular
component $\phi^\theta$ has a unique simple zero at $\theta=\pi/2$
in the interval $0<\theta<\pi$. The zeros of the vector field are therefore the points $(r_i,\pi/2)$ with $f'(r_i)=0$. Each such zero is isolated whenever $r_i$ is an isolated stationary point of $f$.
Only those zeros that also satisfy $f(r_i)=0$ correspond to degenerate horizons.
Therefore, with the convention \eqref{eq:top-static-vector}, the corresponding topological charge can be easily obtained by doing the integral, after selecting the appropriate contours.
For a simple zero, reversing the contour orientation would flip all local charges, but it would not change the relative distinction between cold and Nariai branches.  Once the convention is fixed, the topological charge is an invariant local index of the extremal branch.
It cannot change under smooth deformations of the parent geometry unless the zero ceases to be regular, which is exactly what happens at higher-order endpoints such as the ultracold point.
At an ultracold horizon, $f$ has a triple root, so $f'$ has a double zero and keeps the same sign on both sides of the horizon. The local winding number is then zero.

\subsection{The sign correspondence}

To illustrate the correspondence between $\varepsilon$ and winding number, Kerr-dS$_4$ is the most economical example because the cold and Nariai limits occur in the same parent family.  We take
\begin{equation}
f(r)=\frac{\Delta_r}{r^2}=(1+\frac{a^2}{r^2})\left( 1-\frac{r^2}{L^2}\right)-\frac{2m}{r}.
\end{equation}
The extremal conditions \eqref{eq:top-extremal-static} give
\begin{equation}
a^2=\frac{r_i^2(L^2-3r_i^2)}{L^2+r_i^2}, \qquad m=\frac{r_i(L^2-r_i^2)^2}{L^2(L^2+r_i^2)},
\end{equation}
where $r_i$ is the degenerate radius. 
The form
\begin{equation}
f(r)=-\frac{1}{r^2 L^2} (r-r_-)(r-r_+)(r-r_c)(r+r_-+r_++r_c),
\end{equation}
is more convenient for analyzing the two extremal branches.

\begin{figure}[ht]
    \centering
\includegraphics[width=0.34\textwidth]{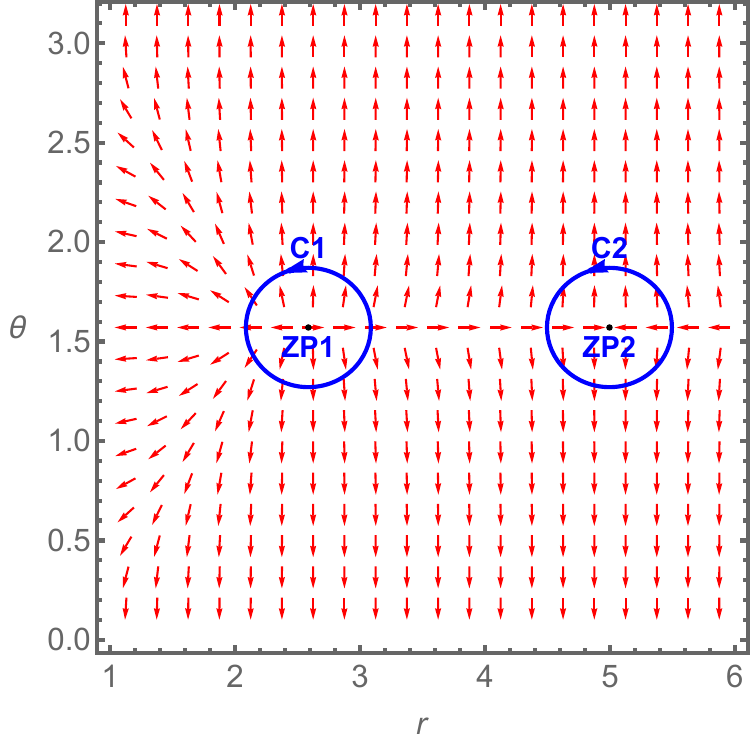}
    \caption{Normalized vector field for a non-extremal Kerr-dS$_4$ parent geometry in the $(r,\theta)$ plane.  The two zero points are denoted by $ZP1$ and $ZP2$, respectively.  The contours $C_1$ and $C_2$ isolate the two candidate zero points and allow the local winding numbers to be computed.}
    \label{Fig:thkd}
\end{figure}

We now recover the two nonzero signs from the winding of the normalized vector field around the corresponding simple zeros of $\phi$. 
The non-extremal radial function has two positive stationary points. A stationary point becomes a degenerate horizon when $f(r)$ also vanishes there. In Fig.~\ref{Fig:thkd}, the two zeros of $\phi^r=f'(r)$ appear as the two zero points of the normalized vector field in the $(r,\theta)$ plane.  Each zero can be surrounded by a small contour,
\begin{equation}
\left\{ \begin{array}{l} r=A\cos\omega+r_0,\\ \theta=B\sin\omega+\theta_0, \end{array} \right.
\end{equation}
where $(r_0,\theta_0)$ is the zero under consideration. We take $A,B>0$ and increase $\omega$ from $0$ to $2\pi$.
The winding number is then obtained from \eqref{eq:top-contour-charge}.

\begin{figure*}[hbt]
    \centering
    \subfloat[Normalized vector field.\label{Fig:thkdc}]{\includegraphics[width=0.34\textwidth]{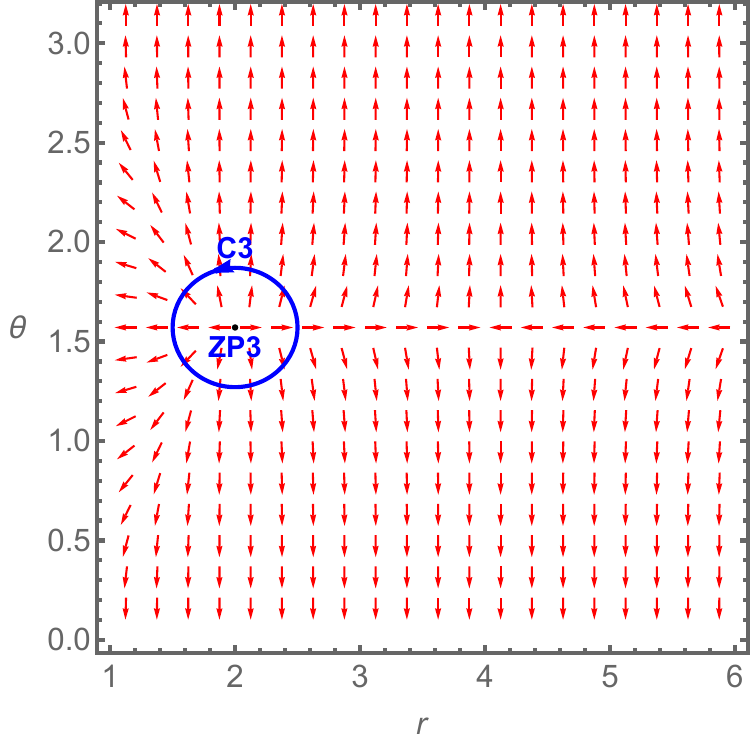}}~~~~~~~~
    \subfloat[Accumulated angle.\label{Fig:WkdC}]{\includegraphics[width=0.51\textwidth]{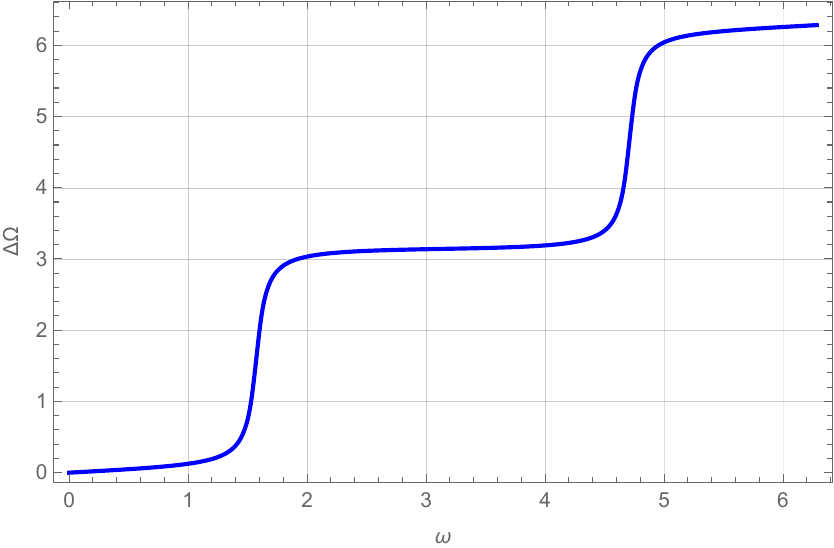}}
    \caption{Topological charge of the Kerr-dS$_4$ cold branch.  The contour surrounds the zero plotted at $r_C=2$, and the normalized vector winds once with positive orientation.}
    \label{cold}
\end{figure*}

\begin{figure*}[hbt]
    \centering
    \subfloat[Normalized vector field.\label{Fig:thkdN}]{\includegraphics[width=0.34\textwidth]{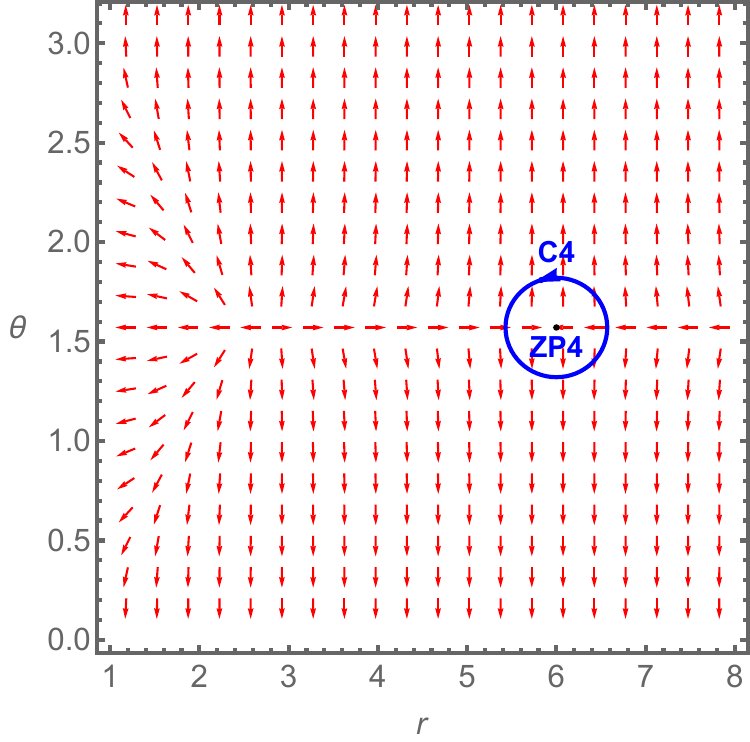}}~~~~~~~~
    \subfloat[Accumulated angle.\label{Fig:WkdN}]{\includegraphics[width=0.51\textwidth]{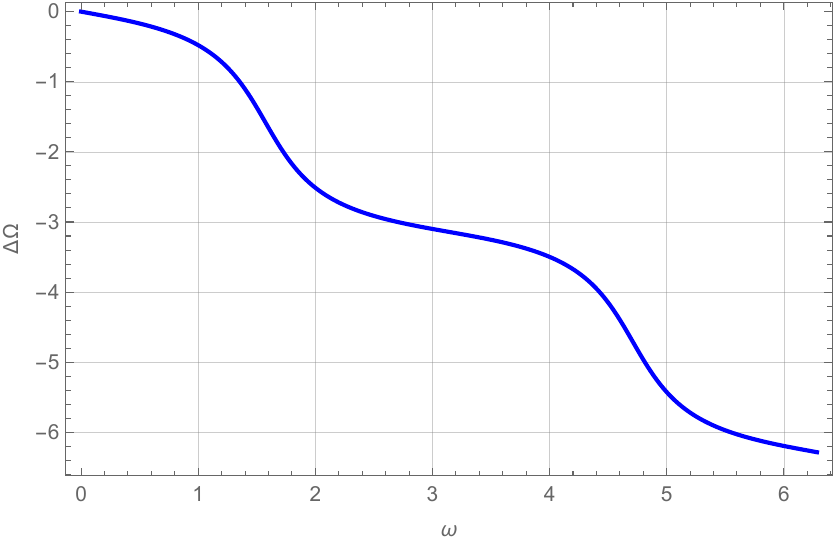
    }}
    \caption{Topological charge of the Kerr-dS$_4$ Nariai branch.  The contour surrounds the zero plotted at $r_N=6$, and the normalized vector winds once with negative orientation.}
    \label{N}
\end{figure*}

For the parent Kerr-dS family, the zeros of $\phi$ associated with the cold and Nariai branches carry opposite winding numbers.
For the cold branch, the projected tensor lift has $\varepsilon_C=+1$.  The topological vector field gives the same sign.  Around the cold zero, the accumulated angle is $\Delta\Omega=2\pi$, so
\begin{equation}
Q_C=+1,  \qquad \varepsilon_C=+1 .
\end{equation}
The corresponding normalized vector field and winding-angle plot are shown in Fig.~\ref{cold}, which illustrates the local winding on the cold branch. As we traverse the positively oriented contour $C_3$ once, the normalized vector makes one counterclockwise turn.

For the Nariai branch, the projected tensor lift has $\varepsilon_N=-1$.  The winding reverses orientation.  The accumulated angle is $\Delta\Omega=-2\pi$, giving
\begin{equation}
Q_N=-1,  \qquad \varepsilon_N=-1 .
\end{equation}
Fig.~\ref{N} shows this negative winding explicitly. We traverse $C_4$ with the same positive orientation, but the normalized vector makes one clockwise turn.

The ultracold endpoint deserves a separate discussion. At $r_i^2=L^2(2/\sqrt{3}-1)$, all three horizons coalesce, and the radial function satisfies $f''(r_i)=0$. Consequently, the Jacobian of the vector field $\phi$ vanishes at $p=(r_i,\pi/2)$, and the local winding number can no longer be determined from the sign of the Jacobian. The zero nevertheless remains isolated, so its winding number is still well defined through the contour integral in Eq.~\eqref{eq:top-contour-charge}. To evaluate this winding number, we substitute the ultracold mass and rotation parameters into the Kerr-dS$_4$ radial function and obtain
\begin{equation}
    \phi^r=f'(r)
    =-\frac{2}{L^2r^3}(r-r_i)^2
    \left(r^2+2rr_i+3r_i^2\right).
\end{equation}
Unlike the cold and Nariai limits, the radial component $\phi^r$ does not change sign across the degenerate horizon. In particular, $\phi^r\leq 0$ on both sides of $r_i$. As a sufficiently small contour enclosing $p$ is traversed counterclockwise, the normalized vector field $\widehat{\phi}$ remains confined to the left semicircle of the unit circle. Since this semicircle is contractible, the normalized map has zero winding number,
\begin{equation}
    Q_{\mathrm{uc}}
    =\frac{1}{2\pi}\oint_C\dd\Omega=0.
\end{equation}
The vanishing winding number at the ultracold endpoint also admits a natural interpretation in terms of topological charge conservation. As illustrated in Fig.~\ref{Fig:thkd}, the two zeros associated with the local minimum and maximum of the radial function carry opposite winding numbers, $+1$ and $-1$, respectively. As the ultracold endpoint is approached, these two zeros merge into a single degenerate zero. Since the total winding number on a contour enclosing both zeros remains invariant as long as no zero crosses the contour, the resulting zero carries the net charge
\begin{equation}
    Q_{\mathrm{uc}}=(+1)+(-1)=0.
\end{equation}
Thus, the ultracold limit can be understood as the coalescence of two zeros with opposite topological charges, providing a geometric explanation for the vanishing winding number.

\section{Further examples and the geometric origin}
\label{example}

This section examines the correspondence between the local topological charge $Q_i$ and the sign $\varepsilon_i$ of the first-order eigenvalue shift of tensor soft modes across several black hole families. The first subsection considers RN-dS, the BTZ black hole in three dimensions, and the Myers-Perry (MP) black hole in five dimensions.
The second part extends the analysis to regular black holes with multiple horizons in Einstein gravity coupled to nonlinear electrodynamics (NED). We consider the three possible pairwise mergers of adjacent horizons in a four-horizon geometry. The resulting three extremal limits allow us to test the correspondence within a common geometric framework.
The final subsection summarizes the results for representative extremal branches in Table~\ref{tab:compare} and explains the geometric origin of the relation $Q_i=\varepsilon_i$.

\subsection{Further examples}
\begin{figure*}[h]
    \centering
    \captionsetup[subfloat]{
        justification=centering,
        labelformat=parens,
        labelsep=space,
        skip=2pt}
    \newcommand{\BHplot}[1]{
        \includegraphics[
            width=0.35\textwidth,
            keepaspectratio
        ]{pic/#1} }
    \begin{tabular}{@{}c@{\mbox{~~~~~~~~}}c@{}}
        \subfloat[RN-dS$_4$ (cold) with $Q_i=+1$\label{Fig:rdC}]{
            \BHplot{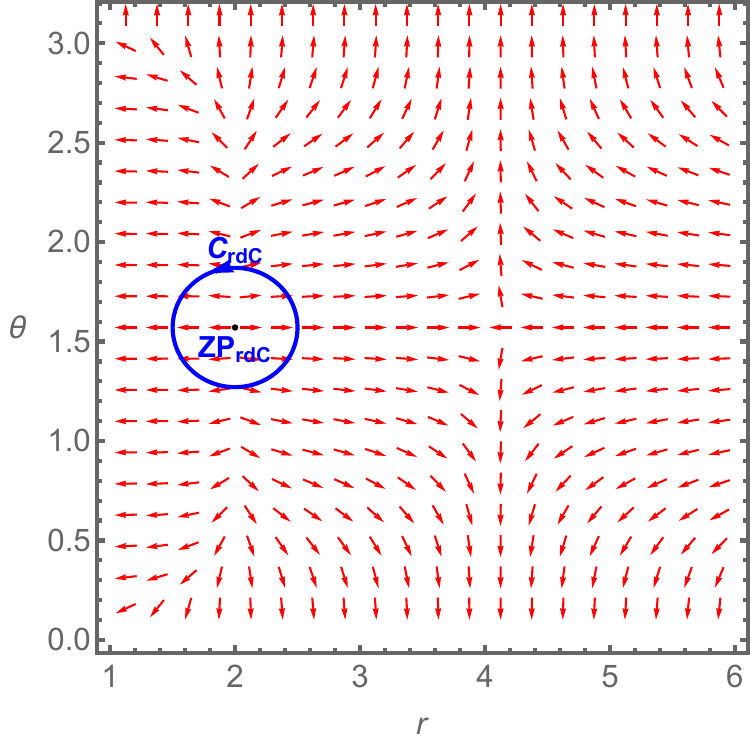}}
        &
        \subfloat[RN-dS$_4$ (Nariai) with $Q_i=-1$ \label{Fig:rdN}]{
            \BHplot{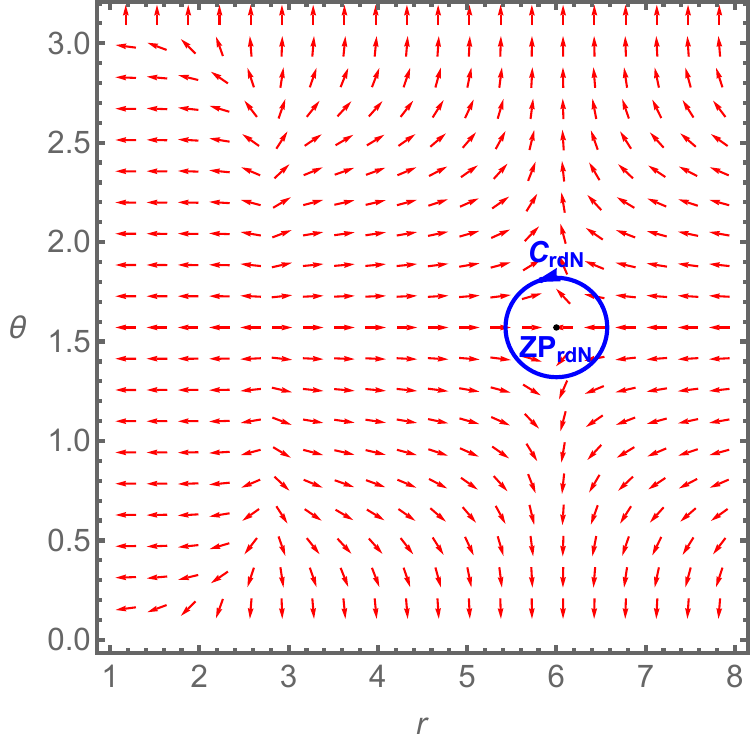}}\\

        \subfloat[BTZ (cold) with $Q_i=+1$\label{fig:B3}]{\BHplot{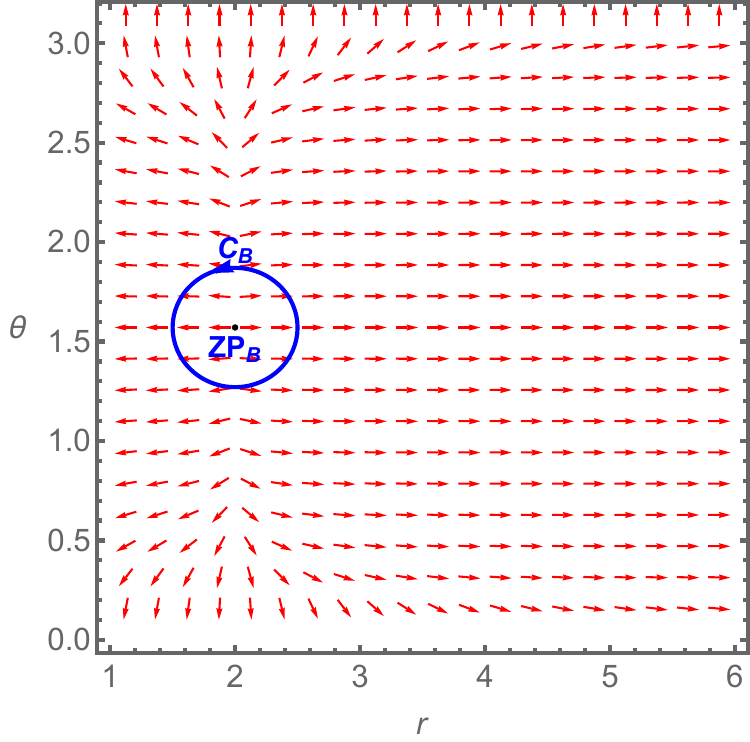}}
        &
        \subfloat[5D Myers-Perry (cold) with $Q_i=+1$\label{fig:MP}]{
            \BHplot{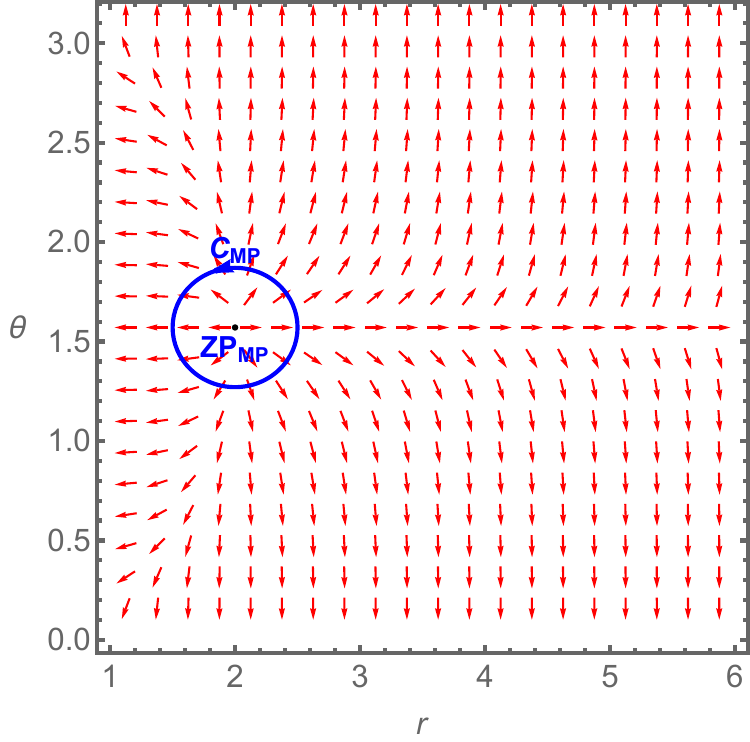}}
    \end{tabular}

    \caption{Normalized vector fields and local winding numbers for the selected extremal black hole branches. 
    The blue contours enclose the zeros of $\phi$ at $(r_i,\pi/2)$, where $r_i$ denotes the degenerate horizon radius of the corresponding extremal branch.
    }
    \label{fig:topology-grid}
\end{figure*}

The examples presented in this subsection illustrate the correspondence between the topological charge $Q_i$ and the spectral sign $\varepsilon_i$ across several families of black holes. The associated normalized vector fields are displayed in Fig.~\ref{fig:topology-grid}.

For the RN-dS$_4$ black hole, the radial metric function takes the form
\begin{equation}
    f(r)=1-\frac{2M}{r}+\frac{Q^2}{r^2}-\frac{r^2}{L^2},
\end{equation}
where $M$ and $Q$ denote the mass and electric charge parameters, respectively, and $L$ is the de Sitter radius. In the nonextremal regime of interest, the three distinct positive roots of $f(r)$, ordered as $r_-<r_+<r_c$, correspond to the inner (Cauchy), outer (event), and cosmological horizons, respectively.

Depending on which pair of adjacent horizons coalesces, two distinct extremal branches arise. The merger of the inner and outer horizons, $r_-=r_+<r_c$, defines the cold branch. The coincidence of the outer and cosmological horizons, $r_-<r_+=r_c$, characterizes the Nariai branch. These two branches also exhibit opposite thermodynamic responses near extremality. At fixed electric charge, a small departure from the cold limit increases both the black hole mass and the event horizon entropy, whereas both quantities decrease upon departure from the Nariai limit~\cite{Maulik:2025phe,Blacker:2025zca}.
A similar distinction emerges from the winding behavior of the normalized vector field. Along a positively oriented contour enclosing the corresponding zero, the vector winds once counterclockwise in Fig.~\ref{Fig:rdC} and once clockwise in Fig.~\ref{Fig:rdN}. With the orientation convention adopted in Eq.~\eqref{eq:top-static-vector}, these opposite winding directions yield $Q_{\mathrm{C}}=\varepsilon_{\mathrm{C}}=+1$ and $Q_{\mathrm{N}}=\varepsilon_{\mathrm{N}}=-1$, respectively. The two branches meet at the ultracold endpoint, where all three horizons coincide and the two-dimensional near-horizon geometry becomes flat~\cite{Castro:2022limits}.

The rotating BTZ black hole extends the analysis to three spacetime dimensions. In units of $8G_3=1$, its radial metric function reads
\begin{equation}
    f(r)=-M+\frac{r^2}{L^2}+\frac{J^2}{4r^2},
\end{equation}
where $M$ and $J$ denote the mass and angular momentum of the black hole, respectively, and $L$ is the AdS radius. At large $r$, the dominant contribution arises from the term $r^2/L^2$, reflecting the asymptotically AdS nature of the spacetime. For $0<|J|<ML$, the equation $f(r)=0$ admits two distinct positive roots corresponding to the inner and outer horizons. As the angular momentum approaches the extremal bound $|J|=ML$, the two horizons coalesce at $r_-=r_+=r_i$, and the radial function simplifies to
\begin{equation}
    f(r)=\frac{(r^2-r_i^2)^2}{L^2r^2},
    \qquad r_i^2=\frac{ML^2}{2}.
\end{equation}
The expansion of $f(r)$ around the degenerate horizon has a positive quadratic coefficient $4/L^2$, identifying the extremal BTZ configuration as a cold black hole.

The final example concerns the five-dimensional MP black hole, characterized by the mass parameter $\mu$ and two independent rotation parameters $a$ and $b$, both of which are taken to be nonzero. The radial function entering the topological construction takes the form
\begin{equation}
    \frac{\Delta_r}{r^4}
    =\frac{(r^2+a^2)(r^2+b^2)}{r^4}-\frac{\mu}{r^2}.
\end{equation}
The contributions from the mass and rotation parameters decay at large radii, so that $\Delta_r/r^4$ approaches unity at spatial infinity, consistent with the asymptotic flatness of the MP spacetime. The existence of two distinct horizons requires $\mu>(|a|+|b|)^2$. Saturating this bound leads to the coincidence of the inner and outer horizons, for which
\begin{equation}
    \frac{\Delta_r}{r^4}
    =\frac{(r^2-r_i^2)^2}{r^4},
    \qquad r_i^2=|ab|.
\end{equation}
Since $r_i>0$, the factor $r^{-4}$ remains finite and positive in the vicinity of the degenerate horizon. The resulting quadratic coefficient is $4/r_i^2$, placing the extremal MP solution on the cold branch as well.

Despite their different spacetime dimensions and asymptotic structures, the BTZ and MP black holes exhibit the same local winding behavior, as illustrated in Figs.~\ref{fig:B3} and~\ref{fig:MP}. The radial components of $\phi$, given by $f'(r)$ and $(\Delta_r/r^4)'$, respectively, both change from negative to positive as $r$ increases through $r_i$. Together with the common angular component, this sign change gives rise to a counterclockwise rotation of $\widehat{\phi}$ by $2\pi$ along a positively oriented contour enclosing the corresponding zero. Evaluating Eq.~\eqref{eq:top-contour-charge} therefore yields a topological charge of $+1$ in both cases.

Independent spectral calculations provide a direct check of this result. For the rotating BTZ black hole, the tensor zero modes acquire positive eigenvalue shifts linear in temperature, as established by near-horizon perturbation theory~\cite{Kapec:2024zdj} and confirmed by an explicit analysis of the Lichnerowicz spectrum in the full black hole geometry~\cite{Kolanowski:2024zrq}. 
For the five-dimensional MP black hole with two nonzero spins, the local winding number is also $+1$, in agreement with the explicit spectral calculation for equal angular momenta~\cite{Maulik:2024dwq}.
The agreement between the local winding numbers and the corresponding spectral signs can thus be summarized as
\begin{equation}
    Q_{\mathrm{BTZ}}=\varepsilon_{\mathrm{BTZ}}=+1,
    \qquad
    Q_{\mathrm{MP}}=\varepsilon_{\mathrm{MP}}=+1.
\end{equation}
For BTZ, the dual conformal field theory predicts a $T^{3/2}$ prefactor in the near-extremal partition function at fixed angular momentum~\cite{Ghosh:2020BTZ}. The same temperature dependence follows from the linear lifting of the tensor zero modes and can also be recovered from the graviton quasinormal spectrum~\cite{Kapec:2024zdj}.


\subsection{Non-trivial example: Multihorizon black holes}

Regular multihorizon black holes provide a particularly interesting setting in which to further examine the correspondence between the topological charge and the spectral sign. Such solutions arise in Einstein gravity coupled to nonlinear electrodynamics (NED), as demonstrated in \cite{Rodrigues:2020pem}. Explicit examples admitting four horizons include the Bardeen-Culetu and Balart-Culetu solutions. For other multihorizon solutions in nonlinear electrodynamics, see Ref.~\cite{Gao:2021many}.
We classify the three possible mergers locally, without assuming that a single choice of NED Lagrangian and a single parameter variation realize all three.

For the present analysis, the explicit form of the NED Lagrangian is unnecessary, since the relevant information is encoded in the horizon structure of the background spacetime. The static, spherically symmetric metric takes the form
\begin{equation}
    ds^2=-f_4(r)\dd t^2+\frac{\dd r^2}{f_4(r)}
    +r^2d\Omega_2^2,
    \label{eq:four-horizon-metric}
\end{equation}
where $f_4(r)$ is regular at the origin and approaches unity at spatial infinity. In the four-horizon regime, the equation $f_4(r)=0$ admits four distinct positive roots, ordered as
\begin{equation}
    0<r_1<r_2<r_3<r_4.
\end{equation}
Since the four horizons are simple, the sign of $f_4(r)$ alternates across successive horizons. In particular, the interval $r_2<r<r_3$ constitutes a static region, bounded on either side by the two nonstatic regions $r_1<r<r_2$ and $r_3<r<r_4$.

\begin{figure}[hbt]
    \centering
    \includegraphics[width=0.5\textwidth]{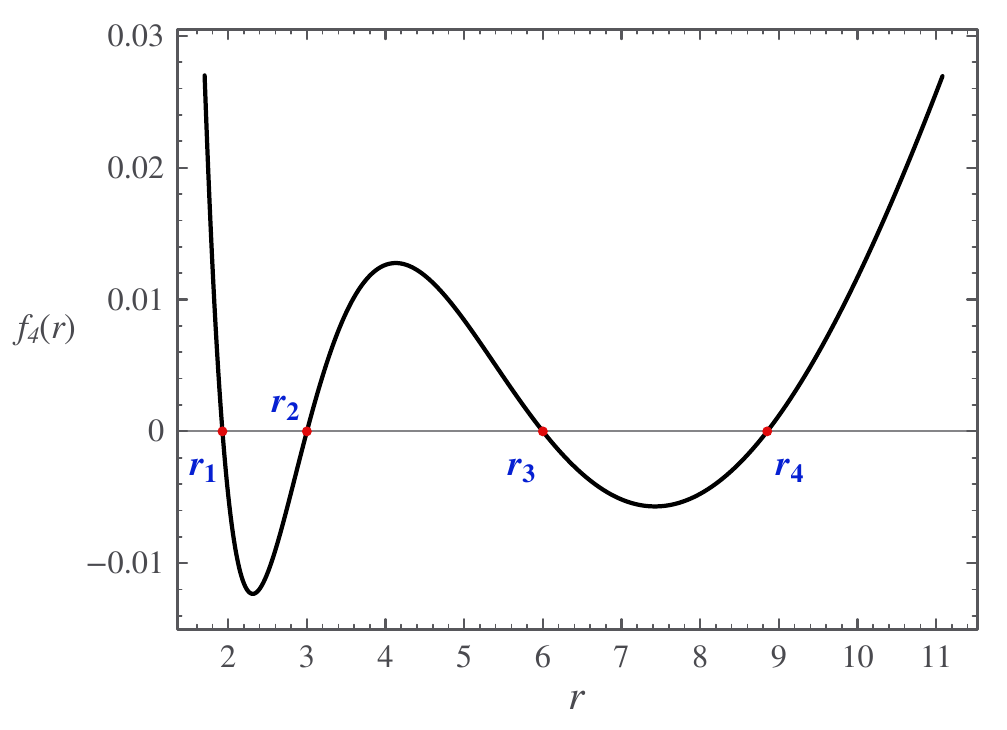}
    \caption{Schematic illustration of a four-horizon black hole in nonlinear electrodynamics. The mergers of the innermost and outermost pairs of horizons correspond to the cold branch $C$ and the ZTCH branch $Z$, respectively, while the merger of the two middle horizons corresponds to the Nariai-like branch $N$.}
    \label{fig:f1}
\end{figure}

\subsubsection{Horizon mergers and spectral signs}

We now determine the spectral sign $\varepsilon_i$ for each of these extremal branches.
As illustrated schematically in Fig.~\ref{fig:f1}, the four horizons define three distinct pairs of adjacent horizons. The extremal configurations considered here arise when one such pair coalesces, while the remaining two horizons stay distinct and nondegenerate.
In the following, we consider a static observer located in the intermediate region $r_2<r<r_3$.
For such an observer, the horizons at $r_2$ and $r_3$ play the roles of a black hole horizon and a cosmological horizon, respectively, in analogy with the static patch of Schwarzschild--dS spacetime.
A similar observer-dependent interpretation of horizons in regular multihorizon spacetimes has been discussed in Refs.~\cite{Bronnikov:2012multihorizon,Dymnikova:2018horizons}.
With a common normalization of the timelike Killing vector, the temperatures associated with these two horizons are given by $T_b={f_4'(r_2)}/{4\pi}$ and $T_c=-{f_4'(r_3)}/{4\pi}$.
The merger of the innermost pair of horizons, $r_1=r_2$, gives rise to the cold limit, in which $T_b=0$ while $T_c$ remains finite and positive.
Conversely, the merger of the outermost pair, $r_3=r_4$, leads to $T_c=0$ while $T_b$ remains finite and positive.
We refer to this configuration as the zero-temperature cosmological horizon (ZTCH) limit.
The merger of the two intermediate horizons, $r_2=r_3$, corresponds to the Nariai-like limit, in which the two boundaries of the static region coincide.
The four-horizon solution thus provides an example in which a Nariai-like limit can be realized in an asymptotically flat spacetime.
Let $C$, $N$ and $Z$ denote the cold, Nariai-like and ZTCH limits, respectively. Near a regular double root, write $f_4(r)=(r-r_i)^2g_i(r)$ with $g_i(r_i)\ne0$. The signs on the two sides of each merging pair give $g_i(r_i)>0$ for $C$ and $Z$, and $g_i(r_i)<0$ for $N$. 

As explicitly demonstrated in Appendix \ref{AppA}, the first-order eigenvalue shifts of the tensor soft modes can be expressed as
\begin{equation}
   \delta\lambda_n
=\varepsilon_i
\frac{ |n|T}{16Gr_i}+\mathcal{O}(T^2),
\qquad |n|\geq2\,,
\end{equation}
with associated spectral signs summarized as
\begin{equation}
\begin{array}{c|c|c}
    \text{~~~~~~Extremal branch~~~~~~} & \text{~~~~~~Horizon configuration~~~~~~}
    &  ~~~~~~~~~\varepsilon_i~~~~~~~~~ \\ \hline
    C\ \text{(cold)} & r_1=r_2<r_3<r_4
    & \varepsilon_C=+1 \\[3pt]
    N\ \text{(Nariai-like)} & r_1<r_2=r_3<r_4
    & \varepsilon_N=-1 \\[3pt]
    Z\ \text{(ZTCH)} & r_1<r_2<r_3=r_4
    & \varepsilon_Z=+1
\end{array}.
\end{equation}
Remarkably, although the three extremal branches differ in their horizon merger mechanisms and the curvature scales of their near-horizon geometries, the normalized eigenvalue shifts retain the same universal form, with the corresponding spectral signs given by

\begin{equation}
   (\varepsilon_C,\varepsilon_N,\varepsilon_Z)
=(+1,-1,+1). 
\end{equation}
This result provides an explicit and nontrivial test of the correspondence between topological charge and spectral sign in multihorizon black holes.
If the correspondence $Q_i=\varepsilon_i$ holds, the independently computed local winding numbers must reproduce the alternating sequence $(+1,-1,+1)$ of the spectral signs.
To test this prediction, we next analyze the normalized vector field $\widehat{\phi}$ for each extremal branch and determine the corresponding local winding number.

\subsubsection{Local winding numbers of the three extremal branches}

\begin{figure*}[!htbp]
    \centering
    \subfloat[Cold branch $C$.\label{Fig:f4C1}]{%
        \includegraphics[width=0.32\linewidth]{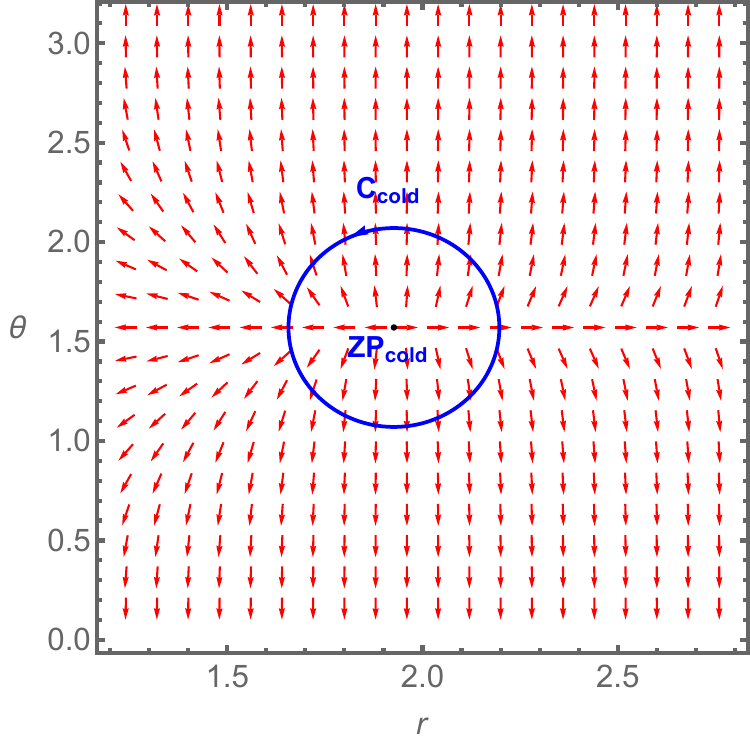}%
    }\hfill%
    \subfloat[Nariai-like branch $N$.\label{Fig:f4D}]{%
        \includegraphics[width=0.32\linewidth]{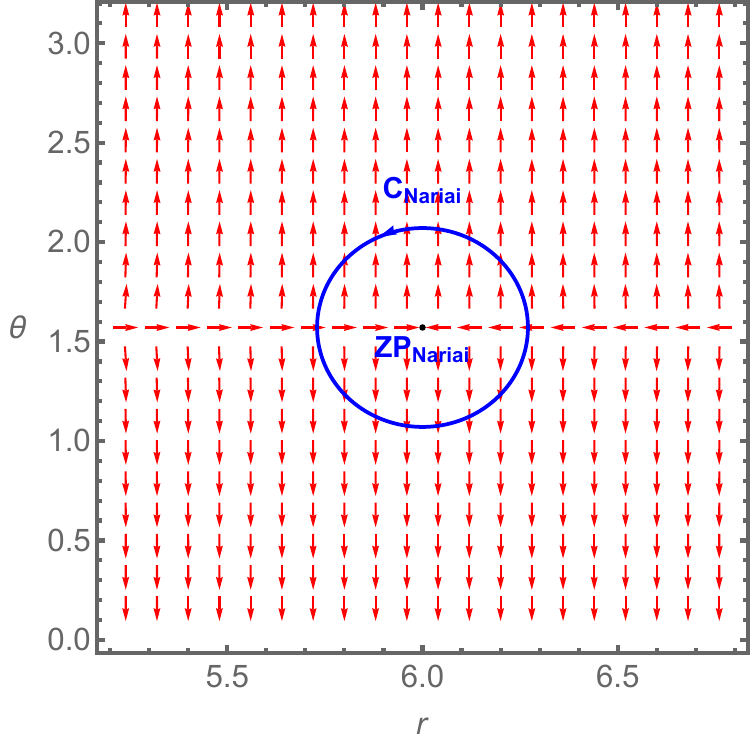}%
    }\hfill%
    \subfloat[ZTCH branch $Z$.\label{Fig:f4C2}]{%
        \includegraphics[width=0.32\linewidth]{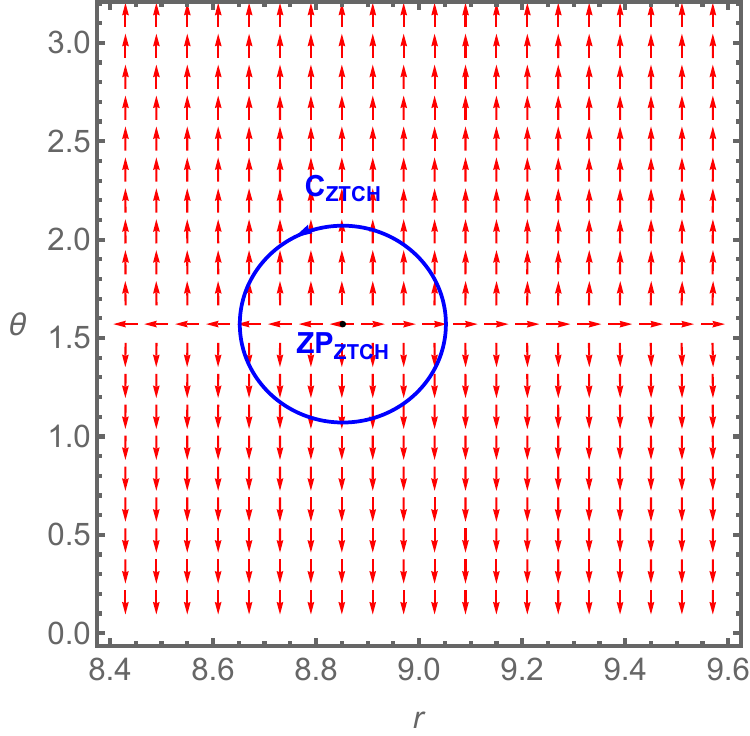}%
    }
    \caption{Local winding of the normalized vector field near the
    three double horizons. The red arrows indicate the direction of
    $\widehat{\phi}$, and we traverse each blue contour counterclockwise.}
    \label{Fig:f4}
\end{figure*}

For the four-horizon solution, the prescription in Eq.~\eqref{eq:top-static-vector} gives the vector field
\begin{equation}
    \phi^r=f_4'(r),\qquad
    \phi^\theta=-\cot\theta\,\csc\theta .
    \label{eq:f4-topological-field}
\end{equation}
Let $r_i$ be the double root of $f_4$ on the branch under consideration. Since $f_4'(r_i)=0$ and $\phi^\theta$ vanishes at $\theta=\pi/2$, the field has a zero at $p=(r_i,\pi/2)$. Each contour in Fig.~\ref{Fig:f4} encloses only $p$. As we traverse it counterclockwise, we track the angle of the normalized field $\widehat{\phi}=\phi/\|\phi\|$.

All three panels exhibit the same behavior along the vertical line $r=r_i$. There $\phi^r$ vanishes, while $\phi^\theta$ changes from negative to positive as $\theta$ increases through $\pi/2$. The arrows thus point away from $p$ on both sides of the zero.
The two types of zero differ in the behavior of the field along $\theta=\pi/2$. In panels~\ref{Fig:f4C1} and~\ref{Fig:f4C2}, the horizontal arrows also point outward. The normalized field therefore winds once counterclockwise on branches $C$ and $Z$, giving $\Delta\Omega=+2\pi$. In panel~\ref{Fig:f4D}, the horizontal arrows point toward $p$, forming a saddle. For the same contour orientation, $\widehat{\phi}$ now completes one clockwise turn, so that $\Delta\Omega=-2\pi$.
Writing $Q_{i}$ for the charge associated with the corresponding branch, we find from Eq.~\eqref{eq:top-contour-charge} that
\begin{equation}
    Q_{C}=+1,\qquad Q_{N}=-1,\qquad Q_{Z}=+1 .
    \label{eq:f4-local-charges}
\end{equation}
Although the cold branch $C$ and the ZTCH branch $Z$ correspond to the vanishing temperatures of the black hole horizon and the cosmological horizon, respectively, they share the same winding number, $Q_C=Q_Z=+1$. The Nariai-like branch $N$, where the two horizons coalesce, carries the opposite topological charge, $Q_N=-1$.

\begin{table}[h]
    \centering
    \small
    \renewcommand{\arraystretch}{1.18}
    \begin{tabular}{c|c|c}
    \hline\hline
    Parent branch & Extremal merger or limit & $(Q_i,\varepsilon_i)$ \\
    \hline
    RN$_4$ & cold &  $(+1,+1)$ \\
    RN-AdS$_4$ & cold & $(+1,+1)$ \\
    RN-dS$_4$ & cold & $(+1,+1)$ \\
    Schwarzschild-dS$_4$ & Nariai & $(-1,-1)$ \\
    RN-dS$_4$ & Nariai & $(-1,-1)$ \\
    RN-dS$_4$ & ultracold & $(0,0)$ \\
    Four-horizon NED & $r_1=r_2$ & $(+1,+1)$ \\
    Four-horizon NED & $r_2=r_3$ & $(-1,-1)$ \\
    Four-horizon NED & $r_3=r_4$ & $(+1,+1)$ \\
    Kerr or Kerr-Newman & cold & $(+1,+1)$ \\
    Kerr-(A)dS or KN-(A)dS & cold & $(+1,+1)$ \\
    Kerr-dS or KN-dS & Nariai & $(-1,-1)$ \\
    Kerr-dS & ultracold & $(0,0)$ \\
    BTZ & cold & $(+1,+1)$ \\
     5D Myers-Perry & cold & $(+1,+1)$ \\
    \hline\hline
    \end{tabular}
    \caption{Topological and spectral signs for representative extremal branches. The topological entry is the local winding number of the parent radial diagnostic with the orientation convention fixed in \eqref{eq:top-static-vector}. The spectral entry is the sign $\varepsilon_i$ in the projected Lichnerowicz lift.  
    At the Kerr-dS$_4$ ultracold endpoint, the contour integral around the degenerate zero gives $Q_i=0$, and $\varepsilon_i=0$ labels the flat limiting throat.}
    \label{tab:compare}
\end{table}

\subsection{Geometric origin of the correspondence}

The preceding examples reveal a consistent agreement between the local winding number $Q_i$ and the spectral sign $\varepsilon_i$ across a variety of extremal black hole geometries. Since these two quantities arise from different aspects of the black hole geometry, it is natural to ask whether their agreement has a common geometric origin.
Table~\ref{tab:compare} compares the local winding numbers $Q_i$ with the spectral sign parameters $\varepsilon_i$ for the extremal branches examined here. In the cold limits of RN$_4$, RN-AdS$_4$, and RN-dS$_4$, the merger of the inner and event horizons gives $(Q_i,\varepsilon_i)=(+1,+1)$ despite the different asymptotic geometries. Within RN-dS$_4$, both signs reverse when the event and cosmological horizons merge. This Nariai limit gives $(-1,-1)$, as in Schwarzschild-dS$_4$. At the ultracold endpoint of RN-dS$_4$, all three horizons coincide and the pair becomes $(0,0)$. Kerr and Kerr-Newman black holes yield the same pair for a given branch and asymptotic geometry. In both families, the cold branches in asymptotically flat and AdS spacetimes give $(+1,+1)$, while the Nariai branches in de Sitter space give $(-1,-1)$. 
Kerr-dS$_4$ also admits cold, Nariai, and ultracold limits~\cite{Mariani:2025hee}. The corresponding pairs $(Q_i,\varepsilon_i)$ obtained here coincide with those of RN-dS$_4$ in all three limits, including $(0,0)$ at the ultracold endpoint.
In three dimensions, the cold limit of the BTZ black hole likewise gives $(+1,+1)$. The same holds for the five-dimensional MP black hole with two nonzero spins.

For every regular double horizon in Table~\ref{tab:compare}, the local winding number determines the sign of the first-order eigenvalue shift $\delta\lambda_n$ of the tensor soft modes. 
According to the result of Eq.~\eqref{eq:universal-epsilon}, we obtain
\begin{equation}
    Q_i=\varepsilon_i=\operatorname{sgn}(\delta\lambda_n)
    \label{eq:rotating-summary}
\end{equation}
for sufficiently small $T>0$ and fixed $|n|\geq 2$. The two signs agree because both are fixed by the curvature of the two-dimensional near-horizon base $\mathcal{M}_2$. We use $f$ to denote the radial metric function for static solutions, and we take $f=\Delta_r/r^2$ for four-dimensional Kerr-type solutions. For the five-dimensional MP solution we use $f=\Delta/r^4$. With the convention of Eq.~\eqref{eq:top-static-vector}, $\phi^r=f'(r)$ and $\left.\partial_\theta\phi^\theta\right|_{\theta=\pi/2}=1$, so the local index at a double root $r_i$ is $Q_i=\operatorname{sgn}f''(r_i)$. The same quadratic term in $f$ fixes the sign of the curvature. A local minimum gives an $\mathrm{AdS}_2$ base on a cold branch, whereas a local maximum gives a $\mathrm{dS}_2$ base on a Nariai or Nariai-like branch. Thus $Q_i=-\operatorname{sgn}R_2$, where $R_2$ is the Ricci scalar of $\mathcal{M}_2$.

Note that our geometric definition of the topological charge is closely related to the thermodynamic construction in Ref.~\cite{Bhattacharya:2024extremal}, where the potential $\Phi(S,\theta)=M(S,X)\csc\theta$ is used to characterize extremal black holes, with $X$ denoting the remaining thermodynamic variables held fixed.
For positive mass, the local topological charge at a nondegenerate extremal point is given by the sign of $\partial^2 M/\partial S^2$ at fixed $X$.
To see the connection, consider the horizon equation $f(r,M;X)=0$ and regard $M$ as a function of the horizon radius $r$ at fixed $X$.
At a regular double horizon, $f=\partial_r f=0$ implies $M'(r_i)=0$, provided that $\partial_M f\neq0$.
Differentiating the horizon equation once more gives
\begin{equation}
    \left(\frac{\partial^2 M}{\partial S^2}\right)_X
    =\frac{M''(r_i)}{[S'(r_i)]^2}
    =-\frac{\partial_r^2 f}{\partial_M f\,[S'(r_i)]^2}.
\end{equation}
Hence, whenever $\partial_M f<0$ and $S'(r_i)\neq0$, the thermodynamic topological charge coincides with the geometric charge $Q_i$ defined here, with the same orientation convention.

The local index is invariant under the rescaling $\widetilde f=Af$ for any smooth $A$ with $A(r_i)>0$. Indeed, the double-root conditions $f(r_i)=f'(r_i)=0$ imply
\begin{equation}
    \widetilde f''(r_i)=A(r_i)f''(r_i),
    \qquad
    \operatorname{sgn}\widetilde f''(r_i)
    =\operatorname{sgn}f''(r_i).
\end{equation}
For example, in the nonrotating limit of the Kerr-Newman solution, $\Delta_r=r^2 f(r)$, where $f(r)$ is the Reissner-Nordstr\"om metric function. Using the extremality conditions $f(r_i)=f'(r_i)=0$ in Eq.~\eqref{eq:top-extremal-static}, one obtains $\Delta_r''(r_i)=r_i^2 f''(r_i)$. Since $r_i>0$, the two radial functions have second derivatives of the same sign at the degenerate horizon and therefore yield the same local winding number.
The spectral analysis in Sec.~\ref{sec2} independently yields $\varepsilon_i=-\operatorname{sgn}R_2$, in agreement with the geometric expression for $Q_i$. In rotating geometries, the angular projection factor $\langle\sigma\rangle^{-1}$ is strictly positive and therefore modifies only the magnitude of the first-order eigenvalue shift, leaving its sign unchanged.
At an ultracold endpoint, $f$ has a triple root at $r_i$, so that $f''(r_i)=0$ and the preceding argument for regular double horizons no longer applies. Since $f'$ does not change sign across $r_i$, the normalized vector field $\hat{\phi}$ remains confined to a closed semicircle as a sufficiently small contour around $(r_i,\pi/2)$ is traversed. Consequently, the local winding number vanishes, $Q_i=0$.
Here $\varepsilon_i=0$ denotes the absence of the corresponding normalizable tensor soft modes on the flat near-horizon base.

\section{Conclusion and outlook}
\label{con}

In this work, we have established a correspondence between the local topological charge of an extremal black hole branch and the spectral sign of its near-horizon tensor soft modes. For each regular double horizon considered here, the independently calculated topological charge
$Q_i$ and spectral sign $\varepsilon_i$ satisfy
\begin{equation}
    Q_i=\varepsilon_i=\operatorname{sgn}(\delta\lambda_n),
    \qquad |n|\geq 2,
\end{equation}
for fixed $n$ and sufficiently small $T>0$. With the four-dimensional normalization adopted in this work, the first-order eigenvalue shift can be expressed directly in terms of the topological charge as
\begin{equation}
    \delta\lambda_n
    =Q_i\,\frac{1}{\langle\sigma\rangle}\,
    \frac{|n|T}{16G\,r_i}.
\end{equation}
This relation provides a direct topological criterion for determining the sign of the eigenvalue shift from the parent black hole metric, without explicitly constructing the tensor zero modes or evaluating the perturbed Lichnerowicz operator.

The correspondence originates from the common dependence of $Q_i$ and $\varepsilon_i$ on the local behavior of the radial metric function at the degenerate horizon. With our orientation convention, the cold branches carry $Q_i=+1$, while the Nariai and Nariai-like branches carry $Q_i=-1$. This distinction persists in rotating geometries, where the positive angular projection factor modifies only the magnitude of the eigenvalue shift. 
Moreover, the topological charge remains invariant under smooth deformations that preserve the regular double horizon. We have verified this correspondence for black holes with different asymptotic geometries, horizon structures, and spacetime dimensions. 
In particular, the four-horizon geometry illustrates how the sign depends on which pair of horizons merges, which provides a nontrivial example. The three possible mergers of adjacent horizons, $r_1=r_2$, $r_2=r_3$, and $r_3=r_4$, yield the same alternating sequence $(+1,-1,+1)$ for both $Q_i$ and $\varepsilon_i$. For an observer in the intermediate static region, the Nariai-like merger of its two boundaries gives a negative shift even though the spacetime is asymptotically flat.

The topological charge $Q_i$ determines the sign of the leading tensor eigenvalue shift as the temperature is raised slightly from zero. This result assumes that the corresponding tensor zero modes are normalizable under the chosen boundary conditions, that the angular projection factor is positive, and that the tensor modes do not mix with other zero modes at first order in temperature. If such mixing occurs, the coupled modes must be analyzed together to determine their eigenvalue shifts. At an ultracold endpoint, $f$ has a triple root and the Jacobian of the auxiliary vector field becomes singular. Since $f'$ retains the same sign across the root, the local winding number vanishes, $Q_i=0$. Here $\varepsilon_i=0$ denotes the absence of the corresponding normalizable tensor soft modes on the flat near-horizon base under the assumed boundary conditions. As the three horizons coalesce, the expansion about a double root need not remain uniform, and the near-horizon scaling and mode normalization require separate analysis. On the cold branch, the Euclidean Gaussian integral over each real tensor soft-mode amplitude converges. On the Nariai branch, the analytically continued quadratic form is negative in this sector, and the corresponding Gaussian integral diverges along the real axis. The topological charge identifies the need for a contour prescription but determines neither the contour nor the phase of the integral. The choice of integration contour and the evaluation of the full gauge-fixed one-loop partition function remain separate issues~\cite{GIBBONS1978141,Marolf:2022ntb,Liu:2023jvm,Blacker:2025zca}. This convergence criterion applies only to the near-horizon reparametrization sector. A complete one-loop calculation must also account for the remaining gravitational fluctuations, gauge and matter fluctuations, ghost determinants, and any independent boundary modes allowed by the boundary conditions. Assessing thermodynamic stability requires specifying an ensemble and examining the corresponding response functions, while Lorentzian stability requires a separate analysis of time-dependent perturbations with the appropriate global boundary conditions.

One direction for future work is to identify the conditions under which the angular projection reduces to a single positive factor in more general warped and fibered throats, particularly those with several independent angular momenta. Coupled fluctuations in NED and higher-derivative gravity raise a related question. 
Can the local winding number, supplemented by information about the couplings, constrain the number of negative eigenvalues of the projected quadratic form?
Deriving the effective action and path integral measure for near-horizon reparametrizations on the cold and Nariai branches could clarify how $Q_i$ enters the quadratic Schwarzian kernel or its de Sitter counterpart and how the integration contour is selected. Finally, a joint scaling limit in which the temperature and the distance from an ultracold endpoint both tend to zero could reveal how the normalizability of the modes changes and whether a distinct low-energy description emerges.

\section*{Acknowledgements}

This work is supported by the National Natural Science Foundation of China (Grant No. 12405073) and the Natural Science Foundation of Tianjin (Grant No. 25JCQNJC01920).

\appendix

\section{Eigenvalue lift for Multihorizon geometries}
\label{AppA}

In this appendix, we compute the first-order tensor eigenvalue shifts that determine the spectral signs $\varepsilon_i$ for the multihorizon geometries discussed in the main text.
We extend the calculation of Ref.~\cite{Cheng:2026urz} to the three adjacent horizon mergers of the regular four-horizon black hole.

Consider the static, spherically symmetric metric used in the main text
\begin{equation}
    ds^2=-f_4(r)\,dt^2+\frac{dr^2}{f_4(r)}+r^2d\Omega_2^2.
\end{equation}
Suppose that $f_4(r)$ has exactly four simple positive roots,
\begin{equation}
    0<r_1<r_2<r_3<r_4.
\end{equation}
Since $f_4(r)>0$ outside the outermost horizon, we can write
\begin{equation}
    f_4(r)=\mathcal H(r)(r-r_1)(r-r_2)(r-r_3)(r-r_4),
\end{equation}
where $\mathcal H(r)$ is smooth and positive for $r>0$.
Let $r_i$ denote the double root that forms when two adjacent horizons merge, with $i=C,N,Z$ labeling the three branches.
For a static observer in the intermediate region $r_2<r<r_3$, the horizons at $r_1$ and $r_2$ serve as the inner and outer black hole horizons, respectively.
The observer sees $r_3$ as a cosmological horizon, beyond which lies a fourth horizon at $r_4$.

Following Ref.~\cite{Cheng:2026urz}, we expand $f_4(r)$ through cubic order about a double root $r_i$ with $f_4''(r_i)\ne 0$.
We project the first-order variation of the Lichnerowicz operator onto the normalized tensor zero modes of the extremal near-horizon geometry.
All terms proportional to $f_4'''(r_i)$ cancel upon radial integration.
The factor $|f_4''(r_i)|$ cancels when we express the horizon separation in terms of the temperature $T$.
The resulting eigenvalue shift is
\begin{equation}
    \delta\lambda_n
    =\varepsilon_i\frac{|n|T}{16G r_i}+\mathcal{O}(T^2),
    \qquad |n|\geq 2,
\end{equation}
where
\begin{equation}
    \varepsilon_i
    =\begin{cases}
        +1, & r_1=r_2,\\
        -1, & r_2=r_3,\\
        +1, & r_3=r_4.
    \end{cases}
\end{equation}
Thus, at fixed $r_i$ and $\varepsilon_i$, the coefficient of $|n|T$ is independent of the detailed form of $f_4$ or $\mathcal H$.
The two remaining nondegenerate horizons affect the curvature radius of the two-dimensional near-horizon base but do not enter the normalized coefficient explicitly.

In the cold limit, the two innermost horizons coincide, so that $r_1=r_2=r_C<r_3<r_4$.
Writing $f_4(r)=\mathcal H(r)(r-r_C)^2(r-r_3)(r-r_4)$, we obtain
\begin{equation}
    f_4''(r_C)=2\mathcal H(r_C)(r_3-r_C)(r_4-r_C)>0.
\end{equation}
The near-horizon geometry contains an $\mathrm{AdS}_2$ factor with curvature radius $\ell_C$ given by
\begin{equation}
    \ell_C^2=\frac{1}{\mathcal H(r_C)(r_3-r_C)(r_4-r_C)}.
\end{equation}
With the mode normalization and temperature convention of Ref.~\cite{Cheng:2026urz}, we obtain
\begin{equation}
    \delta\lambda_n^{(C)}
    =\varepsilon_C\frac{|n|T}{16G r_C}+\mathcal{O}(T^2),
    \qquad |n|\geq 2,
\end{equation}
where we have $\varepsilon_C=+1$.

The Nariai-like limit occurs when the two horizons bounding the static region coalesce, so that $r_1<r_2=r_3=r_N<r_4$.
In this case, $f_4(r)=\mathcal H(r)(r-r_1)(r-r_N)^2(r-r_4)$, and hence
\begin{equation}
    f_4''(r_N)=-2\mathcal H(r_N)(r_N-r_1)(r_4-r_N)<0.
\end{equation}
The near-horizon geometry contains a $\mathrm{dS}_2$ factor of radius $\ell_N$.
Using the analytic continuation to $-\mathrm{EAdS}_2$ adopted for the Nariai branch, we find
\begin{equation}
    \delta\lambda_n^{(N)}
    =\varepsilon_N\frac{|n|T}{16G r_N}+\mathcal{O}(T^2), \qquad |n|\geq 2,
\end{equation}
with $\varepsilon_N=-1$.

In the ZTCH limit, the two outermost horizons coincide, with $r_1<r_2<r_3=r_4=r_Z$.
The radial function becomes $f_4(r)=\mathcal H(r)(r-r_1)(r-r_2)(r-r_Z)^2$, so that
\begin{equation}
    f_4''(r_Z)=2\mathcal H(r_Z)(r_Z-r_1)(r_Z-r_2)>0.
\end{equation}
The near-horizon geometry again contains an $\mathrm{AdS}_2$ factor, and the eigenvalue shift is
\begin{equation}
    \delta\lambda_n^{(Z)}
    =\varepsilon_Z\frac{|n|T}{16G r_Z}+\mathcal{O}(T^2),
    \qquad |n|\geq 2,
\end{equation}
with sign $\varepsilon_Z=+1$.

We illustrate these results with two examples.
We use $T_b$ and $T_c$ for the black hole and cosmological horizon temperatures, respectively, and $T_N$ for their common leading term near the Nariai-like limit.
For $|n|\geq 2$, we retain only the terms linear in temperature.

\paragraph{Balart-Culetu black hole.}
The radial function for the Balart-Culetu black hole can be written as
\begin{equation}
    f_4^{\mathrm{BalC}}(r)=
    \left(1-\frac{432m_1^4r^2}{(q_1^2+6m_1r)^3}\right)
    \left(1-\frac{2m_2}{r}e^{-\frac{q_2^2}{2m_2r}}\right),
\end{equation}
where $m_1$ and $m_2$ are mass parameters and $q_1$ and $q_2$ are charge parameters.
We fix $m_1=3e$ and $q_1=6\sqrt e$ and vary $m_2$ and $q_2$ to realize the three horizon mergers.
The cold limit occurs at $m_2\simeq 5.134271$ and $q_2\simeq 5.753721$, where the two innermost horizons merge at $r_C\simeq 1.926778$.
For $m_2=3e$ and $q_2=6\sqrt e$, the two intermediate horizons merge at $r_N=6$, giving the Nariai-like limit.
The ZTCH limit occurs at $m_2\simeq 10.030423$ and $q_2\simeq 12.053295$, where the two outermost horizons merge at $r_Z\simeq 8.851963$.
The corresponding first-order shifts of the tensor zero modes are
\begin{equation}
    \begin{aligned}
        \delta\lambda_n^{(C)}
        &\simeq \varepsilon_C\frac{0.032438}{G}|n|T_b,\\[4pt]
        \delta\lambda_n^{(N)}
        &=\varepsilon_N\frac{1}{96G}|n|T_N,\\[4pt]
        \delta\lambda_n^{(Z)}
        &\simeq \varepsilon_Z\frac{0.007061}{G}|n|T_c,
    \end{aligned}
\end{equation}
with $\varepsilon_C=+1$, $\varepsilon_N=-1$, and $\varepsilon_Z=+1$.
These three parameter choices illustrate the correspondence between topological charge and spectral sign in a multihorizon black hole.

\paragraph{Gao black hole.}
The second example is a solution provided in Ref.~\cite{Gao:2021many}, with radial function
\begin{equation}
    f_4^{\mathrm{Gao}}(r)
    =1-\frac{2m}{r}+\frac{q^2}{r^2}
    +\frac{2C_1q^4}{5r^6}
    +\frac{(16C_1^2-4C_2)q^6}{9r^{10}}.
\end{equation}
We use the coupling constants $C_1=-0.0009$ and $C_2=3.14\times 10^{-6}$ of Ref.~\cite{Gao:2021many}.
This spacetime can have four horizons and has a curvature singularity at $r=0$.
For the parameter choices considered here, the low-temperature shifts of the tensor eigenvalues are
\begin{equation}
    \begin{aligned}
        \delta\lambda_n^{(C)}
        &\simeq\varepsilon_C\frac{7.883870}{16G}|n|T_b,\\[4pt]
        \delta\lambda_n^{(N)}
        &\simeq\varepsilon_N\frac{5.769942}{16G}|n|T_N,\\[4pt]
        \delta\lambda_n^{(Z)}
        &\simeq\varepsilon_Z\frac{1.353592}{16G}|n|T_c,
    \end{aligned}
\end{equation}
where again $\varepsilon_C=+1$, $\varepsilon_N=-1$, and $\varepsilon_Z=+1$.

\providecommand{\href}[2]{#2}\begingroup\raggedright\endgroup


\end{document}